\documentclass[letterpaper]{article}

\usepackage[T1]{fontenc}
\usepackage{caption}
\usepackage[english]{babel}
\usepackage{mathtools,tikz-cd,amscd,amsfonts,amsmath,amssymb,graphicx,enumitem,amsthm}
\usepackage{titlesec}

\usepackage{wrapfig}
\usepackage[inkscapelatex=false]{svg}

\usepackage{bigints}

\renewcommand{\thesection}{\Roman{section}}
\renewcommand{\thesubsection}{\Alph{subsection}}
\titleformat{\section}
  {\normalfont\Large\bfseries}
  {\thesection.}
  {0.5em}
  {}

\titleformat{\subsection}
  {\normalfont\large\bfseries}
  {\thesubsection.}
  {0.5em}
  {}

\usepackage{geometry}
\usepackage{setspace}

\usepackage[style = chem-acs]{biblatex}
\usepackage{float}
\newfloat{scheme}{htbp}{los}
\floatname{scheme}{Scheme}
\floatname{chart}{Chart}
\newfloat{graph}{htbp}{loh}

\usepackage{chemformula,siunitx} 
\usepackage[version = 4]{mhchem} 

\usepackage{authblk}
\author[1]{Jinhyeok Kim}
\author[2]{Xing He}
\author[2]{Andrew M. Rappe}
\affil[1]{Department of Mathematics, University of Pennsylvania}
\affil[2]{Department of Chemistry, University of Pennsylvania}

\title{Graph-Based Construction of Insulating Paths for Topological Oxidation State Calculations in Ionic Solids}
\date{\today}

\begin{document}

\maketitle

\begin{abstract}
Oxidation states in ionic solids can be calculated via a first-principles topological approach by displacing a sublattice of atoms by a unit cell in a periodic crystal along a continuous trajectory and calculating the cumulative change in Berry-phase polarization. However, a necessary condition for a valid path is that the crystal must remain insulating. Conventionally, constructing such paths often relied on system-specific chemical intuition and manual adjustment. We introduce an algorithm that combines symmetry-reduced sampling of atomic displacements with a maximum-bottleneck graph search over calculated band gaps to identify a chain of images and construct an insulating path systematically. The discrete chain may be interpolated into a continuous valid displacement path and evaluated through electronic-structure calculations. If the minimum sampled gap falls below the prescribed threshold, we search for displacements of neighboring atoms that raise the gap at the bottleneck. This establishes a systematic approach to finding insulating paths for the purpose of polarization-based oxidation state calculations.
\end{abstract}

\section{Introduction}
Oxidation state (OS) is the usually integer-valued descriptor that connects the composition of a material to its ionic limit, relating to bonding, structure, redox behavior, and electronic and magnetic properties \cite{Karen2016}. OS plays a central role in chemical reasoning, and many authors propose extending the OS idea to convey different chemical meanings beyond the conventional OS concept \cite{Ertural2019, Reitz2026}. Because of its utility, there have also been many proposals towards formulating a rigorous theory of assigning OS to ions in crystalline solids \cite{Sit2011,Jiang2012,ComasVila2025,Walsh2018}. The challenge arises from electronic eigenstates typically being extended Bloch states, while bonding and hybridization distribute the electron density among neighboring atoms \cite{Walsh2017,Walsh2018,ComasVila2025}. Consequently, real-space and orbital-based partitioning schemes may assign different charges to the same atom, even when the chemically accepted OS is unambiguous \cite{Walsh2018,Resta2021}.

A fundamentally different definition was introduced by Jiang \textit{et al.} through the adiabatic transport of ions in solids \cite{Jiang2012}. Rather than assigning electrons to atoms through a static partition of the charge density, this approach identifies the OS with an integer charge transported during a cyclic displacement of an atomic sublattice. Consider a continuous path \(\Gamma(\lambda)\), parametrized by \(\lambda\in[0,1]\), along which a selected atom sublattice is translated by a lattice vector \(\mathbf{R}\) along some continuous path. Under periodic boundary conditions, the initial and final structures are equivalent, and the displacement therefore defines a closed cycle in the configuration space of the periodic crystal. The resulting change in Berry-phase polarization is quantized as
\begin{equation}
    \Delta\mathbf{P}
    =
    N\frac{e\mathbf{R}}{\Omega}
\end{equation}
where \(\Omega\) is the unit-cell volume, and \(N\in\mathbb{Z}\) is the integer OS number \cite{Jiang2012}. 

In practice, \(N\) can be evaluated from first principles using density-functional theory (DFT) and Berry-phase polarization, without introducing any real-space or orbital partition of the electronic density. Because the transported integer charge is site resolved, chemically inequivalent sites of the same element can acquire different values of \(N\), allowing the method to distinguish mixed-valence OS. A practical advantage is that the displacement path can be prescribed as a sequence of ionic configurations without specifying a physical traversal time or solving the nuclear equations of motion. Within the Born–Oppenheimer approximation, the electronic ground state is evaluated at successive configurations, and the Berry-phase polarization is followed along a continuous insulating branch. This allows the charge transported in an adiabatic traversal of the path to be calculated without explicitly simulating time-dependent electronic dynamics. The resulting polarization change over the closed transport cycle yields the quantized transported charge \cite{Jiang2012}.

In this sense, we may say that \(N\) constitutes a topological invariant under continuous deformations of the transport cycle. For a fixed destination of the translated atom, one may show path independence of this quantized polarization response in terms of Born effective charges,
\begin{equation}
\Delta P_{\alpha}[\Gamma]
=
\frac{e}{\Omega}
\sum_{\kappa,\beta}
\int_{\Gamma}
Z^{*}_{\kappa,\alpha\beta}\,
du_{\kappa\beta}
\end{equation}
where \(Z^{*}_{\kappa,\alpha\beta}\) is the Born effective-charge tensor of atom \(\kappa\), relating a displacement in direction \(\beta\) to the induced polarization response in direction \(\alpha\). Define the polarization-response one-form
\begin{equation}
    \omega_{\alpha}
    =
    \frac{e}{\Omega}
    \sum_{\kappa,\beta}
    Z^{*}_{\kappa,\alpha\beta}\,
    du_{\kappa\beta}.
\end{equation}
Consider two distinct paths \(\Gamma_1\) and \(\Gamma_2\) with the same endpoints that can be continuously deformed into one another through an insulating surface \(\Sigma\) in ionic configuration space. Then, considering the closed loop obtained by concatenating $\Gamma_1$ with the reverse of $\Gamma_2$ gives
\begin{equation}
\begin{aligned}
\Delta P_{\alpha}[\Gamma_1]
-
\Delta P_{\alpha}[\Gamma_2]
&=
\int_{\Gamma_1}\omega_{\alpha}
-
\int_{\Gamma_2}\omega_{\alpha} \\
&=
\int_{\Gamma_1}\omega_{\alpha}
+
\int_{\overline{\Gamma}_2}\omega_{\alpha} \\
&=
\oint_{\Gamma_1\circ\overline{\Gamma}_2}
\omega_{\alpha} \\
&=
\int_{\Sigma} d\omega_{\alpha} \\
&=
0.
\end{aligned}
\end{equation}
Here, \(d\omega_{\alpha}\) is the exterior derivative of $\omega_\alpha$ with respect to ionic coordinates. Within a smooth insulating region, the polarization response is locally exact,
\(\omega_{\alpha}=dP_{\alpha}\), and therefore
\(d\omega_{\alpha}=d^2P_{\alpha}=0\). Since the closed loop
\(\Gamma_1\circ\overline{\Gamma}_2\) bounds the insulating deformation surface
\(\Sigma\) under periodic boundary conditions, Stokes' theorem yields that the integral of
\(\omega_{\alpha}\) around this loop vanishes. Hence,
\(\Delta P_{\alpha}[\Gamma_1]=\Delta P_{\alpha}[\Gamma_2]\), and thus homotopic
paths connected entirely through insulating configurations must yield the same
$N$ \cite{Jiang2012}.

A necessary condition for a valid path is that the crystal must remain insulating throughout \(\Gamma\). The bulk polarization of a periodic crystal is a multivalued quantity defined modulo the polarization quantum \(e\mathbf{R}/\Omega\), whereas physically meaningful polarization changes are obtained by adiabatically following the occupied electronic manifold along a continuous structural deformation \cite{KingSmith1993,RevModPhys.66.899}. If the band gap closes in the middle, $\Delta \mathbf{P}$ becomes non-differentiable, and the Born effective charges may become singular at the insulator--metal transition\cite{Jiang2012,Gidopoulos2000}. Therefore, a metallic region obstructs the insulating deformation, and paths belonging to different insulating homotopy classes need not produce the same $N$ \cite{Jiang2012,Resta2021}.

\begin{figure}[h!]
    \centering
    \includegraphics[width=0.9\linewidth]{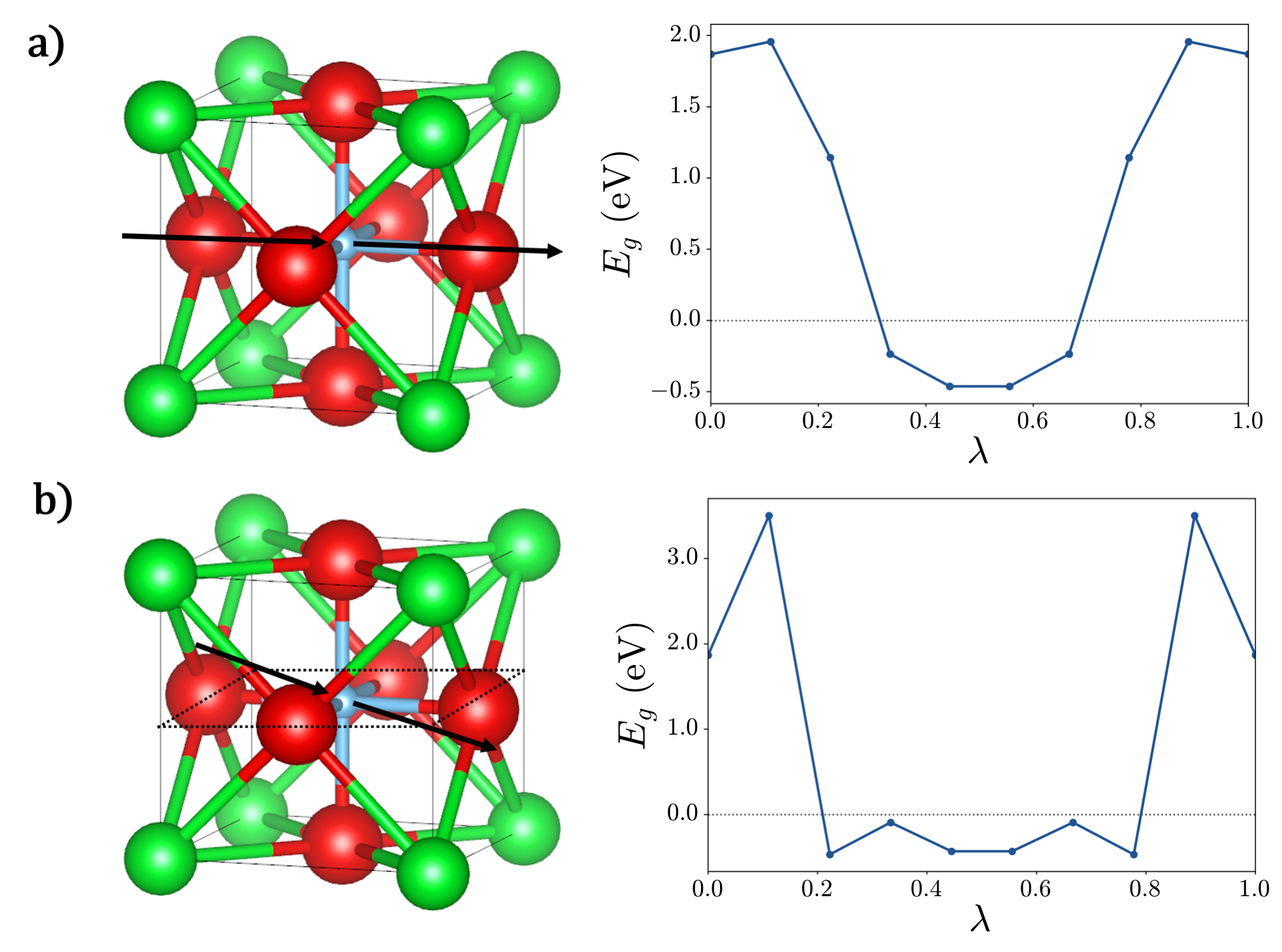}
    \caption{
    Failure of simple Ti displacement paths to preserve the
    insulating gap in cubic SrTiO$_3$.
    (a) A straight trajectory along $(0,1,0)$ passes through an
    O site; the calculated signed indirect gap becomes negative
    as Ti approaches the Sr--O plane.
    (b) A diagonal trajectory along $(1,1,0)$ in the $x$--$y$
    plane avoids direct atomic overlap but nevertheless produces
    an extended metallic interval.
    }
    \label{fig:sto_cartesian_paths}
\end{figure}

This approach turns the OS calculation into a
nontrivial path-construction problem. A direct interpolation between
periodically equivalent atomic sites may bring the displaced atom
arbitrarily close to another atom, producing severe distortions of
its local coordination environment. In cubic SrTiO$_3$, for example,
the straight Ti trajectory along the lattice vector $(0,1,0)$
passes through an O site, and the calculated signed indirect gap
becomes negative as Ti approaches the Sr--O plane
[Fig.~\ref{fig:sto_cartesian_paths}(a)]. Introducing a detour around
the O site avoids direct overlap, but leaves the question of
how much clearance is required to preserve the insulating gap. A minimum interatomic separation, even if motivated by ionic radii, does not by itself provide a definite electronic criterion for selecting the detour radius. A reasonable choice of axis to optimize atomic crowding for Ti in SrTiO$_3$ would be a displacement path along $(1,1,0)$ in the
$x$--$y$, plane allowing Ti to pass through a more open region without direct
atomic overlap. However, much of this path becomes metallic.

The electronic band gap responds to changes in 
bonding environments that cannot be characterized by crystallographic geometry alone. Changes in bond lengths, bond angles,
and structural symmetry can alter orbital hybridization,
band-edge degeneracies, and band dispersion. For example, in SrTiO$_3$,
anisotropic strain and ferroic distortions can have competing
effects on the gap through the splitting of band-edge states
and changes in Ti $3d$--O $2p$ mixing \cite{Berger2011},
while octahedral tilting modifies the electronic band
structure \cite{Zhao2020}.
This sensitivity to the evolving bonding environment helps explain the use of system-specific chemical intuition in previous
path-based OS calculations. For example, insulating
trajectories have been constructed using prescribed detours and
coordinated displacements of neighboring atoms chosen to preserve
selected bonds \cite{Jiang2012}. Such constructions provide useful
physical guidance but do not supply a general numerical rule for
choosing an insulating trajectory in an unfamiliar crystal.
Related polarization-based studies of ionic migration also show
that the response involves collective contributions from the
surrounding atoms, whose importance depends on the material and
migration mechanism \cite{Salles2020}. Together, these observations
motivate a systematic search that evaluates the electronic gap and incorporates neighboring-atom motion when needed.

For the polarization definition of the OS to become generally applicable, the existence of an insulating path must be assessed systematically, and suitable paths must be constructed without case-by-case chemical intervention \cite{Smidt2020,Kruse2023,Poteshman2026}. Here, we introduce a first-principles, graph-based algorithm that represents the accessible ionic configuration space as a network of DFT-evaluated structures and searches this network for a chain of images that connects periodically equivalent ionic sites while preserving the electronic band gap. 

\section{Insulating Path Algorithm}
Consider a periodic crystal with lattice matrix
\(\mathbf{A}=(\mathbf{a}_1,\mathbf{a}_2,\mathbf{a}_3)\)
and atomic configuration
\(\mathbf{X}=(\mathbf{r}_1,\ldots,\mathbf{r}_N)\).
For a selected target atom \(\kappa_0\), we seek a trajectory
\(\Gamma(\lambda)=\mathbf{X}(\lambda)\), with
\(\lambda\in[0,1]\), that translates the target by a lattice vector
\begin{equation}
    \mathbf{R}=\sum_{\alpha=1}^{3}m_\alpha\mathbf{a}_\alpha,
    \qquad
    m_\alpha\in\mathbb{Z},
\end{equation}
while returning all assisting atoms to their initial periodic positions at
the endpoint. The initial and final structures are therefore periodically
equivalent.

The required trajectory must remain insulating,
\begin{equation}
    E_{\mathrm{g}}\!\left(\Gamma(\lambda)\right)
    \geq E_{\mathrm{g}}^{\mathrm{cut}}
    \qquad
    \text{for all }\lambda\in[0,1],
\end{equation}
where \(E_{\mathrm{g}}\) is the calculated Kohn--Sham band gap and
\(E_{\mathrm{g}}^{\mathrm{cut}}\geq0\) is a prescribed threshold.

\begin{figure}[h!]
    \centering
    \includegraphics[width=\linewidth]{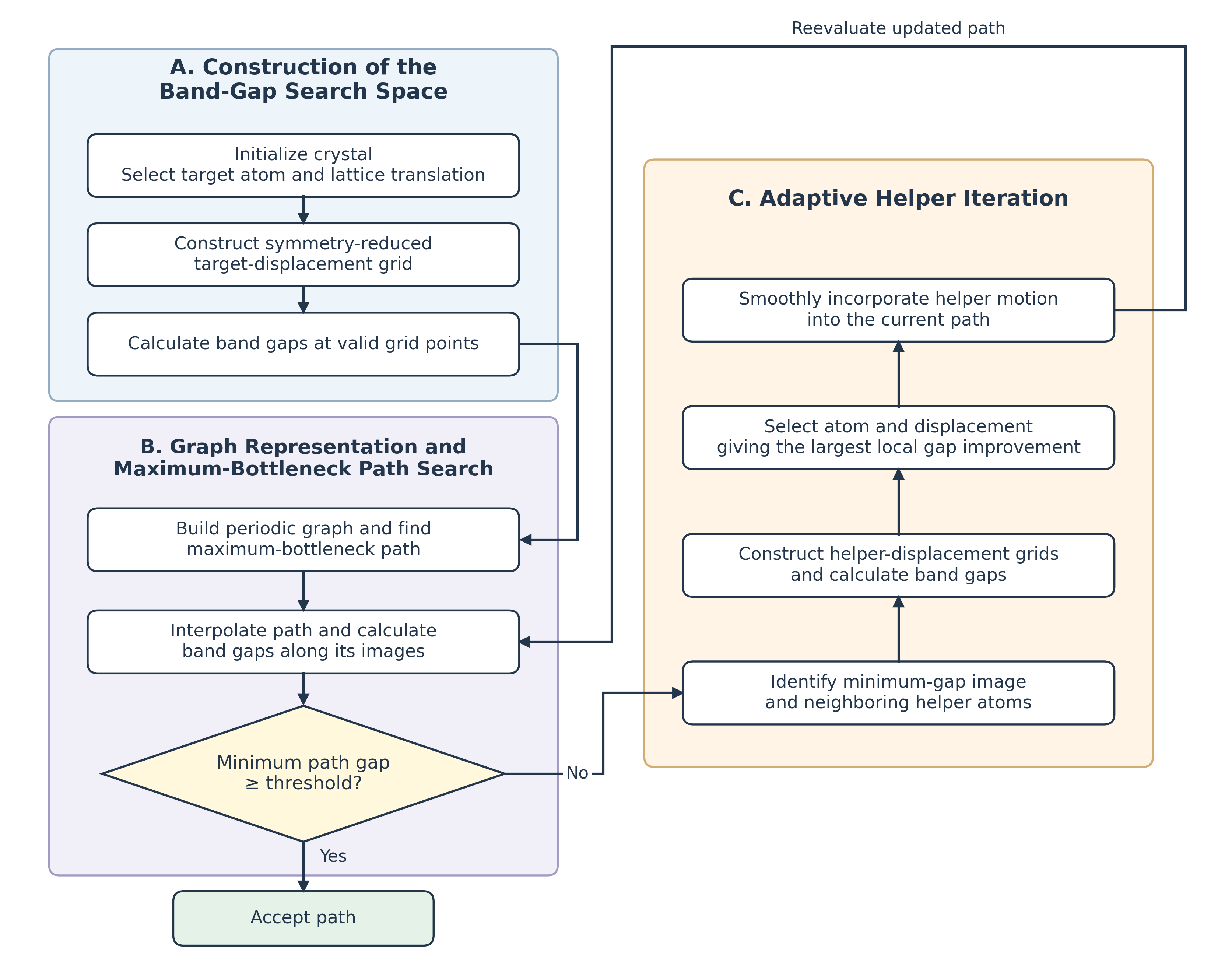}
    \caption{Schematic diagram of the path search algorithm partitioned into three stages.}
    \label{fig:algo}
\end{figure}

The algorithm may be partitioned into three stages. First, the accessible
target-displacement space is sampled and converted into a band-gap-weighted
discrete search space. Second, a graph search identifies
the path that maximizes the minimum band gap amongst sampled points represented as graph nodes. Finally, if interpolation of this discrete path introduces a metallic region, nearby atoms are adaptively displaced to recover an insulating trajectory. A schematic diagram of the full algorithm is illustrated in fig~\ref{fig:algo}.

\subsection{Construction of the Band-Gap Search Space}
\label{sec:search_space}

We first construct a real-space-filling grid of displaced positions for a
selected target atom \(\kappa_0\), over which the electronic band gap is evaluated.
A grid point within one periodic unit cell is expressed in fractional
coordinates as
\begin{equation}
    \mathbf{u}_{ijk}
    =
    \left(
    \frac{i}{n_1},
    \frac{j}{n_2},
    \frac{k}{n_3}
    \right),
    \qquad
    \mathbf{d}_{ijk}
    =
    \mathbf{A}\mathbf{u}_{ijk},
\end{equation}
where \(\mathbf{A}\) is the lattice matrix, and \(n_\alpha\) is the number of
grid divisions along lattice direction \(\mathbf{a}_\alpha\). The division
counts are selected from a requested Cartesian spacing and, when necessary,
adjusted so that the periodic grid is invariant under the relevant crystal
symmetries. Regular grid sampling provides a systematic description of the
available displacement space, but evaluating every grid point independently
would be highly redundant because many target positions generate
symmetry-equivalent crystal configurations and therefore identical electronic
spectra \cite{Gan2021}.

The redundancy is removed by identifying the space-group operations
of the equilibrium crystal using \texttt{spglib} \cite{TogoSpglib2024}.
Let \(\mathbf{x}_{\kappa_0}\) denote the equilibrium fractional position
coordinate of the selected target atom. A space-group operation
$g$ acts on $\mathbf{x_{\kappa_0}}$ as
\begin{equation}
    g(\mathbf{x}_{\kappa_0}) = \mathbf{W}_g\mathbf{x}_{\kappa_0}+\mathbf{w}_g,
\end{equation}
where $\mathbf{W}_g$ is the integer unimodular matrix
representing the linear part of the operation and
$\mathbf{w}_g$ is its fractional translation
\cite{Togo2023,TogoSpglib2024}.

Within the space group $G$ of the equilibrium crystal, we seek
the operations that relate symmetry-equivalent displacements
of the same target atom. Such operations must preserve the
target's equilibrium site modulo a lattice translation. They
form the stabilizer group
\begin{equation}
    G_{\kappa_0}
    =
    \left\{
        g\in G
        \;\middle|\;
        g(\mathbf{x}_{\kappa_0})
        \equiv \mathbf{x}_{\kappa_0}
        \pmod{\mathbb{Z}^3}
    \right\}.
\end{equation}
An action $g \in G_{\kappa_0}$ acts on the position vector of the target atom displaced by the fractional displacement vector $\mathbf{u}$ as
\begin{align}
    g(\mathbf{x}_{\kappa_0}+\mathbf{u})
    &= \mathbf{W}_g(\mathbf{x}_{\kappa_0}+\mathbf{u})
       +\mathbf{w}_g \notag\\
    &= g(\mathbf{x}_{\kappa_0})+\mathbf{W}_g\mathbf{u}.
\end{align}
By definition of $g \in G_{\kappa_0}$, $g(\mathbf{x}_{\kappa_0})$ is periodically equivalent to the equilibrium position $\mathbf{x}_{\kappa_0}$. So the transformed
displacement relative to $\mathbf{x}_{\kappa_0}$ is $\mathbf{W}_g\mathbf{u}$
modulo $\mathbb{Z}^3$. Applying all operations in
$G_{\kappa_0}$ therefore gives the symmetry orbit
\begin{equation}
    \operatorname{Orb}_{G_{\kappa_0}}(\mathbf{u})
    =
    \left\{
        \mathbf{W}_g\mathbf{u}\bmod\mathbb{Z}^3
        \;\middle|\;
        g\in G_{\kappa_0}
    \right\}.
\end{equation}

\begin{figure}[h!]
    \centering
    \includegraphics[width=\linewidth]{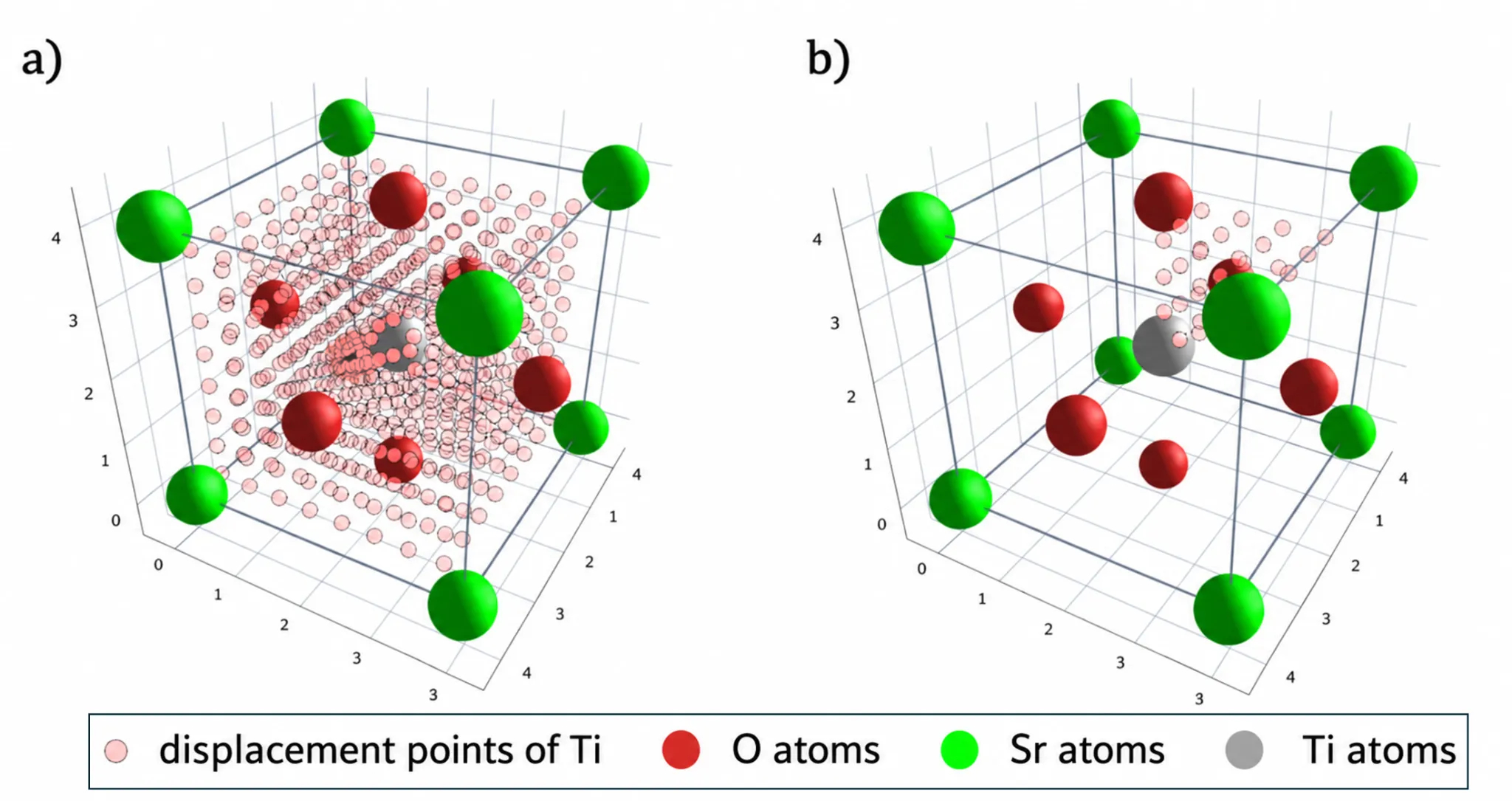}
    \caption{Symmetry reduction of Ti displacements in cubic
    SrTiO$_3$. (a) Each small marker denotes a trial Ti
    position on the $8\times8\times8$ periodic grid with
    a maximum spacing of $0.5$~\AA. All other atoms remain
    fixed. (b) The symmetry operations of the equilibrium
    Ti site (point group $O_h$) partition the 512 trial
    positions into 35 orbits. The small markers show one
    representative from each of the 35 orbits that remain.}
    \label{fig:sto_sym_red}
\end{figure}

Indeed, suppose two displacements $\mathbf{u}$ and $\mathbf{u}'$
belong to the same orbit. Then there is a $g\in G_{\kappa_0}$
such that $\mathbf{W}_g\mathbf{u}\equiv\mathbf{u}'$
modulo $\mathbb{Z}^3$. The corresponding target positions
are symmetry-equivalent because
\begin{equation}
    g(\mathbf{x}_{\kappa_0}+\mathbf{u})
    = g(\mathbf{x}_{\kappa_0})+\mathbf{W}_g\mathbf{u}
    \equiv \mathbf{x}_{\kappa_0}+\mathbf{u}'
    \pmod{\mathbb{Z}^3}.
\end{equation}
The same operation permutes the undisplaced atoms among
equilibrium sites of the same species. It therefore maps
the entire periodic configuration for $\mathbf{u}$ onto
that for $\mathbf{u}'$. Their electronic spectra agree at
symmetry-related wave vectors, so their band gaps are equal
\cite{Gustafsson2025}. We therefore evaluate the band gap for one representative
of each retained orbit and assign that value to all grid
points in the orbit for the subsequent graph search. Figure~\ref{fig:sto_sym_red} illustrates this reduction
for Ti displacements in cubic SrTiO$_3$.

For each retained orbit representative, a self-consistent DFT calculation at the displaced ionic configuration $\mathbf{X}_i$ is
then performed to evaluate the Kohn--Sham eigenvalue gap:
\begin{equation}
    E_{\mathrm{g}}(\mathbf{X}_i)
    =
    E_{\mathrm{CBM}}(\mathbf{X}_i)
    -
    E_{\mathrm{VBM}}(\mathbf{X}_i),
\end{equation}
where $E_{\mathrm{CBM}}, E_{\mathrm{VBM}}$ are the energies of the conduction-band minimum and valence-band maximum, respectively. We use their signed difference for path selection, and a negative value indicates band overlap \cite{KohnSham1965}. Although this quantity may differ from the exact fundamental band gap \cite{ShamSchluter1983}, it serves as an economical numerical estimate of the true band gap within the chosen sample points \cite{PerdewLevy1983}. The displacement grid can always be refined by reducing
the grid spacing, providing a finer resolution of band-gap
variations across the sampled displacement space at the cost
of additional electronic-structure calculations.

\begin{figure}[h!]
    \centering
    \includegraphics[width=\linewidth]{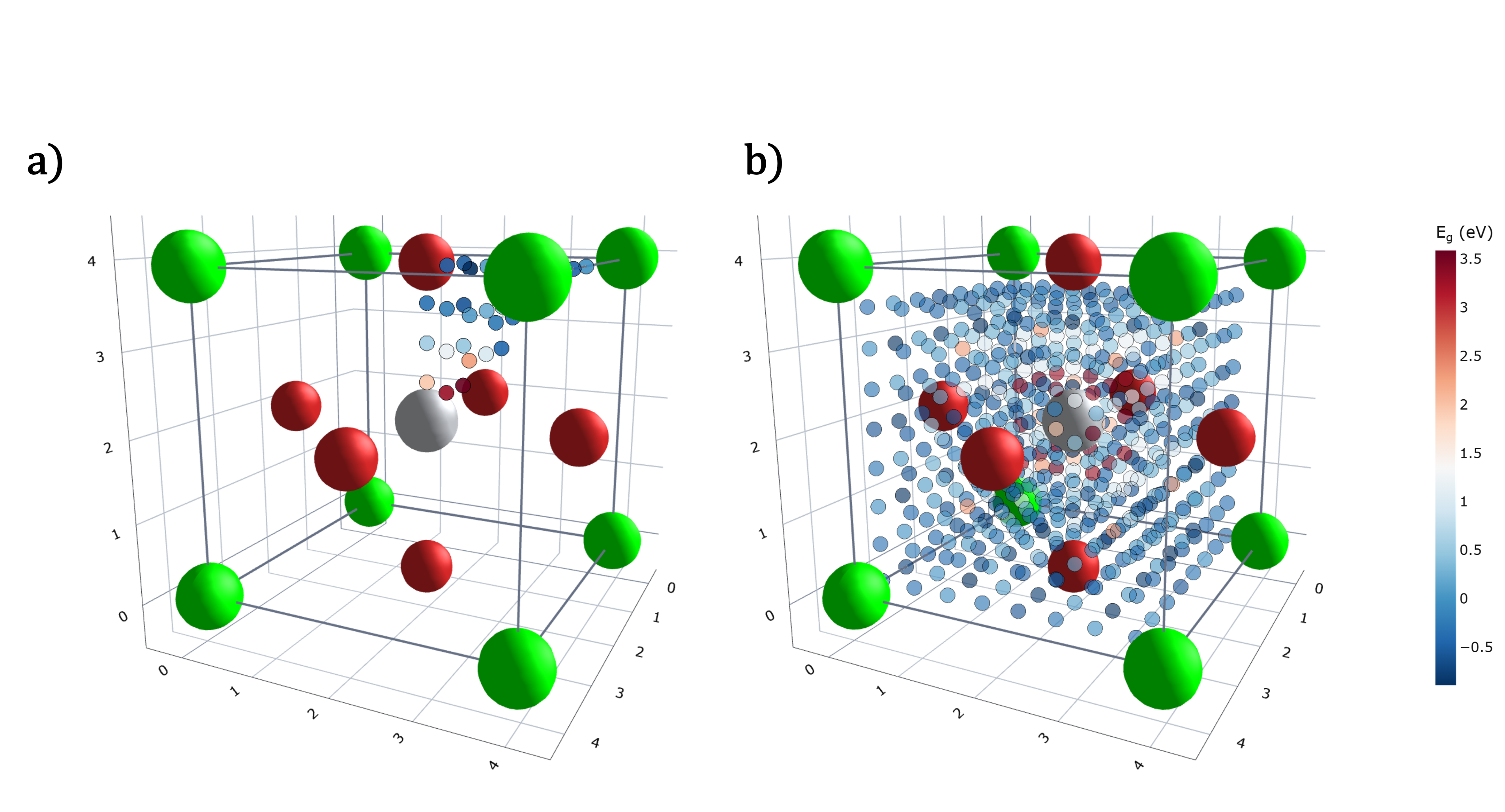}
    \caption{Band gap as a function of Ti displacement in cubic
SrTiO$_3$. (a) Calculated band gaps at the 35 representative
displacements from Fig.~\ref{fig:sto_sym_red}(b).
(b) Band gaps on the full 512-point grid, obtained by assigning
each representative's calculated gap to all displacements in
its symmetry orbit. The color scale gives the band gap
$E_{\mathrm{g}}$ in eV in both panels.}
    \label{fig:sto_gap_unfolding}
\end{figure}

Once all band gaps of symmetry-inequivalent points in the grid are calculated, we then unfold the symmetry-reduced grid to fill the entire space by assigning the calculated $E_{\mathrm{g}}$ for each orbit representative to every other grid point in the same orbit to obtain the discrete scalar field
\begin{equation}
    \mathbf{u}_{ijk}
    \longmapsto
    E_{\mathrm{g}}(\mathbf{u}_{ijk})
\end{equation}
defined over the full target-displacement grid which defines our path search space. A visualization of the unfolding is provided in Fig.~\ref{fig:sto_gap_unfolding}.

\pagebreak
\subsection{Graph Representation and Maximum-Bottleneck Path Search}

The sampled displacement grid is represented as a vertex-weighted
graph whose vertices correspond to ionic configurations and whose
edges connect nearest grid neighbors along each fractional-coordinate
axis. Each vertex therefore has up to six neighbors, one in each $\pm$ along the $x,y,z$ direction. To distinguish
periodically equivalent positions reached after different lattice
translations, we use a lifted graph in which each vertex
$v=(\mathbf{r},\mathbf{n})$ contains a within-cell grid index
$\mathbf{r}$ and an integer cell index $\mathbf{n}\in\mathbb{Z}^3$.
Crossing a periodic boundary wraps the grid index and updates the
corresponding component of $\mathbf{n}$. Periodic copies share the
same calculated band gap $E_{\mathrm{g}}(\mathbf{X}_v)$, where $\mathbf{X}_v$
is the configuration associated with vertex $v$, but remain distinct
search vertices.

For a requested lattice translation
$\mathbf{R}=\sum_{\alpha=1}^{3}m_\alpha\mathbf{a}_\alpha$,
where $\mathbf{a}_\alpha$ are the lattice vectors and
$\mathbf{m}=(m_1,m_2,m_3)$ contains integer translation coefficients,
the source and destination are
\begin{equation}
    v_i=(\mathbf{r}',\mathbf{0}),
    \qquad
    v_f=(\mathbf{r}',\mathbf{m}),
\end{equation}
where $\mathbf{r}'$ denotes the equilibrium target position.
This representation enforces the requested net translation even
though the initial and final configurations are periodically
equivalent. The search is restricted to a finite range of cell
indices,
\begin{equation}
    \min(0,m_\alpha)-p
    \leq n_\alpha \leq
    \max(0,m_\alpha)+p,
    \qquad \alpha=1,2,3,
\end{equation}
where $p$ is a nonnegative integer padding parameter that controls
the additional cells accessible to the path.

Within this search domain, we seek the discrete path whose minimum
vertex gap is as large as possible:
\begin{equation}
    \Gamma^\star
    \in
    \underset{\Gamma:v_i\rightarrow v_f}{\operatorname{arg\,max}}
    \;
    \min_{v\in\Gamma} E_{\mathrm{g}}(\mathbf{X}_v),
\end{equation}
where $\Gamma$ denotes a graph path connecting the source and
destination. This is the maximum-bottleneck, or widest-path,
problem \cite{Pollack1960}. We solve it using a modified Dijkstra
search that propagates bottleneck values rather than additive
distances. Extending a path to a neighboring vertex assigns the
smaller of the existing path bottleneck and the neighbor's gap;
the update is retained only if it improves the best bottleneck
previously found for that vertex. Once the optimal bottleneck
is determined, a breadth-first search restricted to vertices
whose gaps meet or exceed that value recovers a path with the
fewest edges among the bottleneck-optimal paths.

We perform this search for the seven translation vectors with
coefficients $(1,0,0)$, $(0,1,0)$, $(0,0,1)$, $(1,1,0)$,
$(0,1,1)$, $(1,0,1)$, and $(1,1,1)$, and retain the destination
and path with the largest bottleneck. The optimization therefore
selects both the displacement route and its net lattice
translation from the prescribed candidates.

Positive gaps at the graph vertices do not guarantee that the
intervening configurations remain insulating. The selected
discrete path is therefore interpolated linearly between
successive vertices and sampled at uniformly spaced Cartesian
arc-length intervals. Electronic-structure calculations are
performed at the resulting images, and the sampled trajectory
is accepted when
\begin{equation}
    E_{\mathrm{g},\min}^{\mathrm{path}}
    =
    \min_j E_{\mathrm{g}}\!\left(\mathbf{X}^{\mathrm{path}}_j\right)
    \geq E_{\mathrm{g}}^{\mathrm{cut}},
\end{equation}
where $\mathbf{X}^{\mathrm{path}}_j$ is the ionic configuration
at image $j$ and $E_{\mathrm{g}}^{\mathrm{cut}}>0$ is the prescribed
insulating-gap threshold. This acceptance criterion applies
to the evaluated images; finer sampling may reveal unresolved
gap closures between them. Paths that fail the criterion are
passed on to the adaptive helper procedure described next.

\subsection{Adaptive Helper Iteration}

While it is possible in some crystals to generate an insulating path with all atoms other than the target held fixed, there are cases in which all bottleneck-maximized paths across all adjacent lattice destinations do not satisfy the insulating threshold. This implies the need for additional local atomic motion near the corresponding
bottleneck to increase the band gap. We refer to a non-target atom displaced for this purpose as a
\textit{helper atom}, and to its temporary displacement along the path as
\textit{helper motion}. Each helper returns to its initial position by the end of the trajectory, so only the target atom undergoes a net lattice translation. We calculate the polarization change along the full trajectory.

At each iteration, we identify the minimum-gap image of the current path,
\begin{equation}
    j^{*}
    =
    \underset{j}{\operatorname{arg\,min}}\;
    E_{\mathrm{g}}\!\left(\mathbf{X}^{\mathrm{path}}_j\right).
\end{equation}
The target atom is held fixed at its position in this bottleneck configuration,
while neighboring non-target atoms are considered individually as candidate helper atoms. Because we do not necessarily want to globally consider all non-target atoms within the unit cell as helpers, especially for large systems, we set a prescribed radius cutoff from the target atom to consider only neighboring atoms as candidate helpers. For each candidate, a local 3D Cartesian displacement grid is constructed about its current position, and the band gap is evaluated for each sampled displacement, with all
other atomic positions fixed.

Amongst the individually displaced candidate helper atoms, we choose the helper atom that has the largest increase in band gap among its samples and fix the chosen helper at its band-gap optimizing position. The selected helper displacement is then incorporated continuously into the full trajectory rather than applied only to a single image. We add the selected correction to the helper’s current trajectory. The correction reaches its prescribed value at the anchor and vanishes at the path endpoints. The electronic structure is subsequently recalculated along the modified trajectory, and a new minimum-gap image is identified.

The procedure is repeated about the new
minimum-gap configuration until all points along the path satisfy the condition of having a higher gap than the threshold. Successive iterations may therefore introduce
multiple and simultaneous helper motions at different positions along the trajectory until
the entire sampled path lies above the insulating threshold.

Such independent sampling of neighboring atoms avoids explicit enumeration of
their simultaneous displacement combinations. For \(k\) candidate helper
atoms and \(M\) sampled configurations per atom, one iteration therefore
requires approximately \(kM\) electronic-structure calculations whereas
sampling all combinations of \(M\) possible states for \(k\) atoms would scale
as \(M^k\).

\section{Results and Discussion}

We applied the algorithm to more than 20 materials spanning
several chemical and structural families and present representative cases that illustrate complementary aspects of the path construction. In cubic SrTiO$_3$,
we compare helper-assisted Ti transport in the primitive cell
with target-only transport in a $2\times2\times1$ supercell. Moving one Ti atom per \(2\times2\times1\) supercell reduces the fraction of displaced Ti atoms from one to one quarter. This process, which we call supercell dilution,    increases the separation between periodic copies of the displaced Ti atom in the two transverse directions \cite{Jiang2012}. 
For molecular H$_2$O, we compare the paths generated by the
algorithm with those prescribed by Jiang \textit{et al.}%
~\cite{Jiang2012}. Unless otherwise specified, pseudopotentials and plane-wave
cutoffs were selected from the SSSP PBE
library~\cite{Prandini2018}. Brillouin zone k-point grids were selected such that division counts scaled inversely with the corresponding lattice-vector lengths. Berry-phase polarization was unwrapped by selecting, at each successive image, the branch closest to the preceding unwrapped value, assuming that the polarization increments were sufficiently small to resolve the branch continuously. Where rapid polarization
variation made this continuity criterion ambiguous, intermediate
images were added or branch selection was guided by the
polarization increment estimated from  Born effective-charge tensors calculated using density-functional perturbation theory~\cite{Baroni2001}
with Quantum ESPRESSO's \texttt{ph.x}~\cite{Giannozzi2017}.
For consecutive images $j-1$ and $j$, the estimated polarization
increment is
\begin{equation}
    \Delta P_{\alpha,j}^{\mathrm{est}}
    =
    \frac{e}{\Omega}
    \sum_{\kappa,\beta}
    Z^{*}_{\kappa,\alpha\beta}(j)\,
    \bigl[u_{\kappa\beta}(j)-u_{\kappa\beta}(j-1)\bigr],
\end{equation}
where $Z^{*}_{\kappa,\alpha\beta}(j)$ is the
dimensionless Born effective-charge tensor of atom $\kappa$
evaluated at image $j$, and $u_{\kappa\beta}$ is its unwrapped
Cartesian coordinate in direction \(\beta\). The sum runs over moving atoms \(\kappa\) and Cartesian components \(\beta\). We select the branch closest to the preceding unwrapped polarization plus this estimated increment.

\subsection{Ti Displacement in Primitive SrTiO$_3$}

\begin{figure}[!ht]
    \centering

    \begin{minipage}[t]{0.49\linewidth}
        \vspace{0pt}
        \textbf{a)}\par\smallskip
        \includegraphics[width=\linewidth]
        {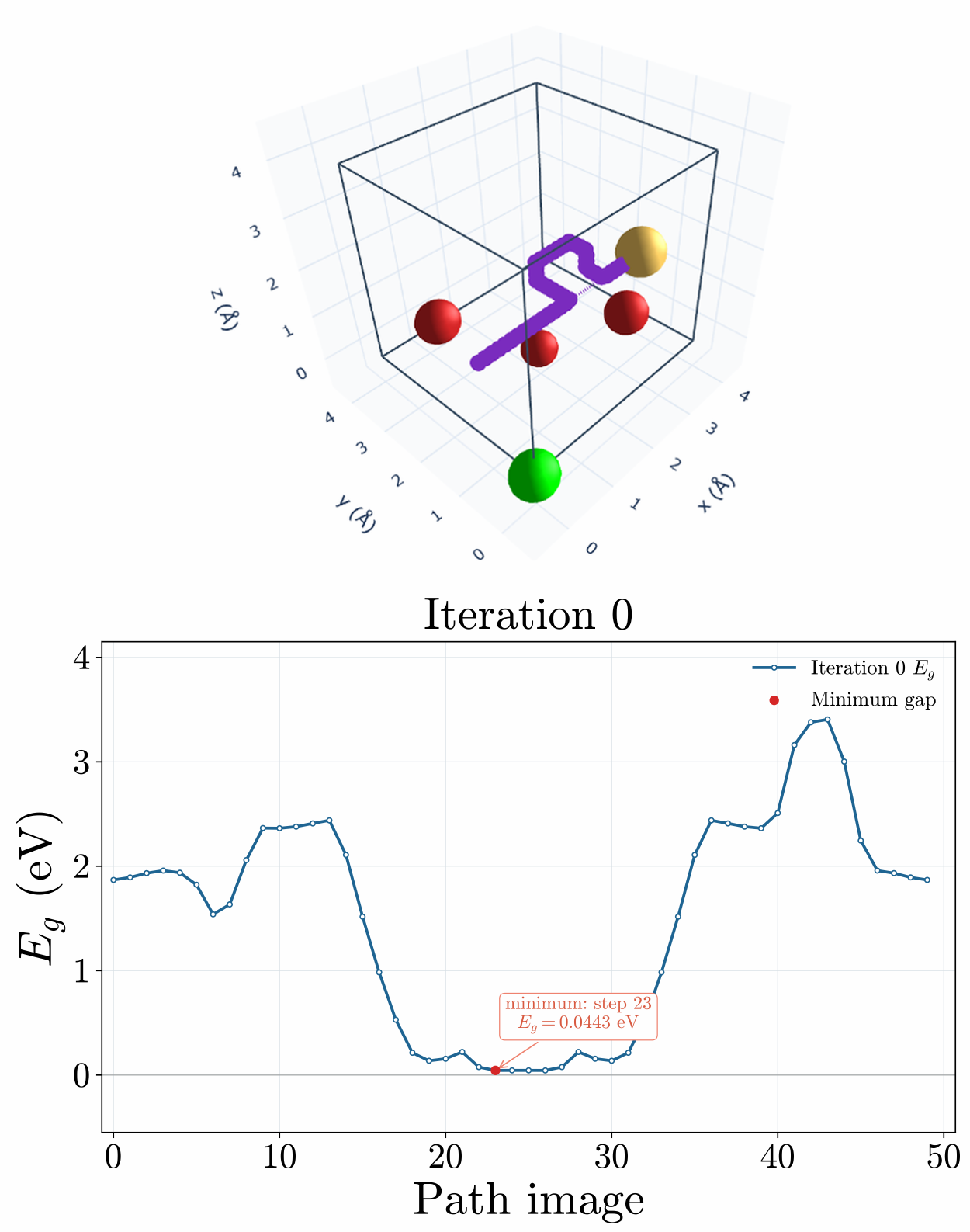}
    \end{minipage}\hfill%
    \begin{minipage}[t]{0.49\linewidth}
        \vspace{0pt}
        \textbf{b)}\par\smallskip
        \includegraphics[width=\linewidth]
        {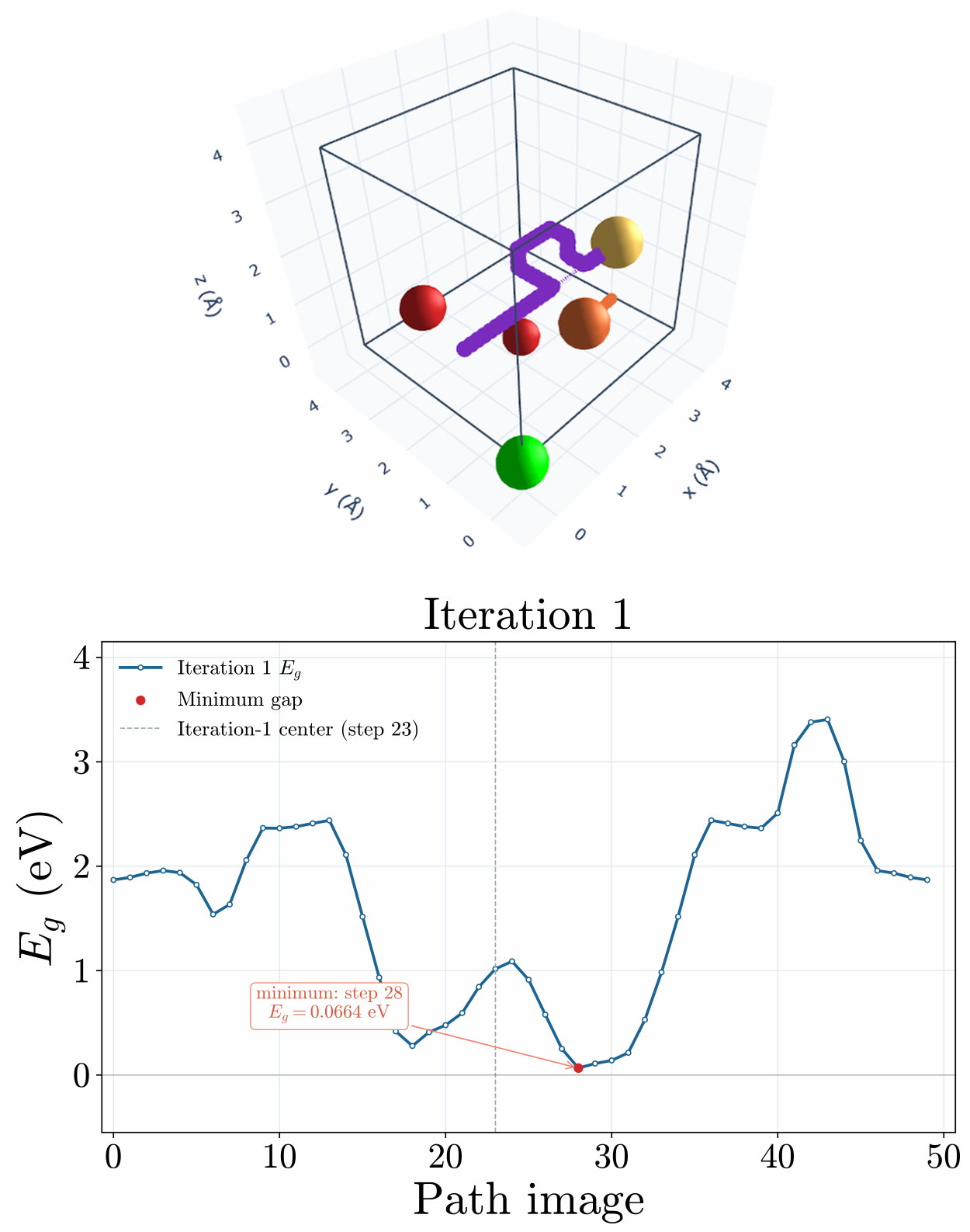}
    \end{minipage}

    \caption{Ti transport in primitive SrTiO$_3$ before
    (a) and after (b) the first helper update. The upper
    panels show the atomic configurations at image~23,
    where the initial path has its smallest gap.
    The lower panels show the signed indirect gap along
    each path; red markers identify the minimum for each
    iteration. The dashed gray line in (b) marks
    image~23, where the gap increases after the update.
    The minimum of the updated path occurs at image~28.}
    \label{fig:sto_helper_paths}
\end{figure}

In the five-atom primitive cell of cubic SrTiO$_3$, the initial
Ti trajectory falls below the prescribed gap threshold when all
other atoms are held fixed. To construct this trajectory
(iteration~0), we apply the maximum-bottleneck search to the
band-gap grid shown in Fig.~\ref{fig:sto_gap_unfolding}. Among
the allowed translations to adjacent cells, the search selects
the destination and discrete path that maximize the minimum
vertex gap. The selected path translates Ti by $(1,0,0)$ in
fractional coordinates. After interpolation and recalculation
over 50 images, the minimum gap is $0.0443~\mathrm{eV}$ at
image~23, below the $0.30~\mathrm{eV}$ threshold used for this
primitive-cell calculation [Fig.~\ref{fig:sto_helper_paths}(a)].
This image provides the starting configuration for the first
helper search.

At each iteration, we use the minimum-gap image of the current
path as the \textit{anchor} for a local search. With Ti fixed
at that image, we scan the three O atoms and the Sr atom within
a periodic distance of $3.5~\text{\AA}$ from Ti. Each candidate
is displaced individually on a $7\times7\times7$ Cartesian grid
centered on its current position. Each displacement component
ranges from $-0.45$ to $+0.45~\text{\AA}$ in increments of
$0.15~\text{\AA}$. During each scan, the other atoms retain
their positions in the current anchor configuration, including
any displacements introduced in earlier iterations.
Table~\ref{tbl:sto_helper_iterations} lists the selected helper
displacements and the resulting changes in the gap.

\begin{table}[h!]
    \centering
    \caption{Helper updates for Ti transport in primitive
    SrTiO$_3$. The anchor is the minimum-gap image of the
    preceding iteration. The vector $\Delta\mathbf{r}$ gives
    the selected helper displacement relative to its position
    at the anchor before the update; $|\Delta\mathbf{r}|$ is
    its magnitude. The local gap change at the anchor is
    $\Delta E_{\mathrm{g}}^{\mathrm{anchor}}$, whereas $E_{\mathrm{g},\min}$ is
    the minimum gap over all 50 images of the indicated
    iteration. Iteration~0 is the initial target-only path.}
    \label{tbl:sto_helper_iterations}
    \small
    \setlength{\tabcolsep}{4pt}
    \renewcommand{\arraystretch}{1.15}
    \begin{tabular*}{\linewidth}
        {@{\extracolsep{\fill}}ccccrrr@{}}
        \hline
        Iter. & Anchor & Helper & $\Delta\mathbf{r}$ &
        $|\Delta\mathbf{r}|$ & $\Delta E_{\mathrm{g}}^{\mathrm{anchor}}$ &
        $E_{\mathrm{g},\min}$ \\
        & image & & (\AA) & (\AA) & (eV) & (eV) \\
        \hline
        0 & -- & -- & -- & -- & -- & $0.0443$ \\
        1 & 23 & O1 & $(-0.45,\,+0.15,\,-0.30)$ &
        $0.56125$ & $+0.9723$ & $0.0664$ \\
        2 & 28 & O3 & $(+0.45,\,+0.15,\,-0.45)$ &
        $0.65383$ & $+0.8125$ & $-0.6062$ \\
        3 & 32 & O3 & $(0,\,+0.30,\,+0.30)$ &
        $0.42426$ & $+1.9564$ & $0.2788$ \\
        4 & 18 & O2 & $(+0.15,\,0,\,+0.15)$ &
        $0.21213$ & $+0.5752$ & $0.5619$ \\
        5 & 30 & O1 & $(+0.15,\,0,\,0)$ &
        $0.15000$ & $+0.2474$ & $0.5714$ \\
        \hline
    \end{tabular*}
\end{table}

The first update illustrates how anchoring modifies the path
[Fig.~\ref{fig:sto_helper_paths}(b)]. At image~23, the search
selects a displacement of O1 that raises the local gap by
$0.9723~\mathrm{eV}$. We impose this displacement at the anchor
and interpolate the O1 motion along the Ti trajectory so that
O1 returns to its original position at the end of the cycle.
The update therefore changes the configurations at neighboring
images as well. A single update can raise several gaps above
threshold, and the next bottleneck can occur at a different
image. The number of helper iterations is consequently not
determined by the number of images initially below threshold.

Successive updates can produce collective motion even though
each scan varies only one atom. In iteration~2, the search
selects O3 at image~28 while retaining the O1 displacement
profile centered on image~23. Where the two profiles overlap,
both oxygen atoms move. In iteration~3, the search selects O3
again, this time at image~32. A helper can thus acquire distinct
corrections at different stages of Ti transport
(Table~\ref{tbl:sto_helper_iterations}).

Improving the gap at the anchor does not guarantee that the
minimum gap along the path will increase. In iteration~2, for
example, the gap at image~28 increases by $0.8125~\mathrm{eV}$,
yet the signed indirect gap at image~32 falls to
$-0.6062~\mathrm{eV}$. Recalculating all images after each
update reveals such band gap changes away from the anchor and identifies
the next configuration to refine. Iteration~4 is the first for
which all 50 images meet the $0.30~\mathrm{eV}$ criterion.
One additional update in iteration~5 raises the minimum sampled
gap from $0.5619$ to $0.5714~\mathrm{eV}$.

The selected displacements also indicate where the helper grid
may limit the search. In each of the first two iterations, at
least one component of the chosen displacement reaches the
$0.45~\text{\AA}$ boundary of the scan. Extending the scan in
that direction could reveal a larger gap at the anchor, although
any resulting improvement along the full path would still need
to be checked.

\begin{figure}[p]
    \centering

    \begin{minipage}[t]{0.04\linewidth}
        \vspace{0pt}
        \textbf{a)}
    \end{minipage}%
    \begin{minipage}[t]{0.94\linewidth}
        \vspace{0pt}
        \centering
        \includegraphics[width=\linewidth]{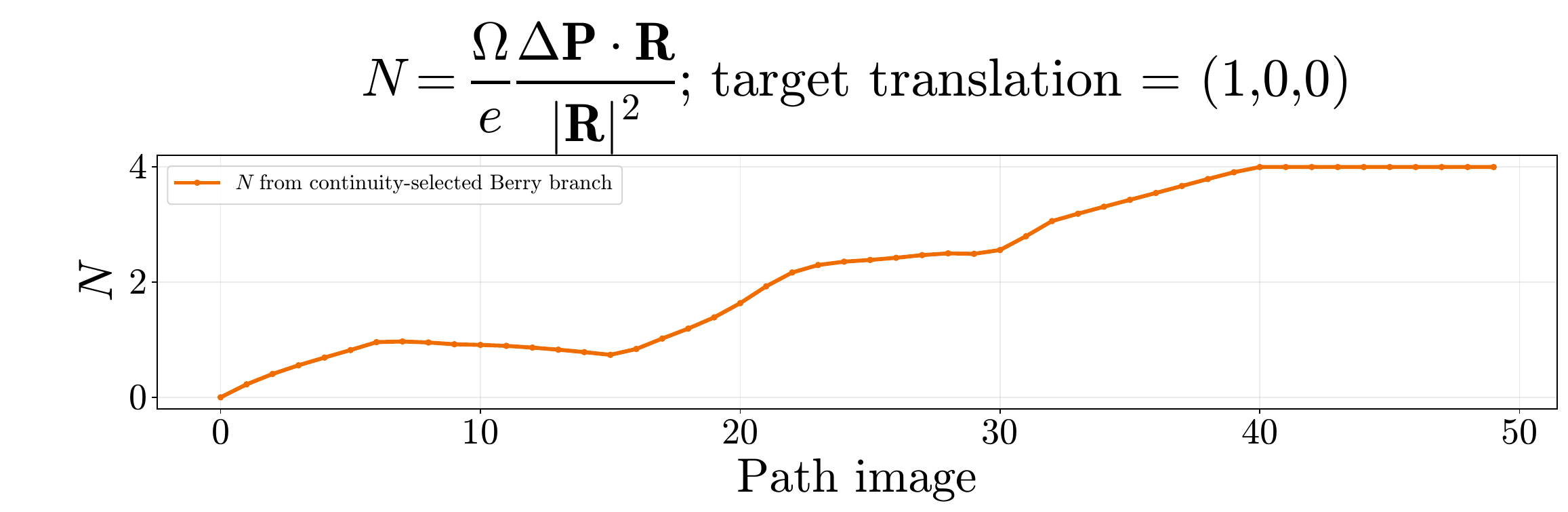}
    \end{minipage}
    \par\smallskip

    \begin{minipage}[t]{0.04\linewidth}
        \vspace{0pt}
        \textbf{b)}
    \end{minipage}%
    \begin{minipage}[t]{0.94\linewidth}
        \vspace{0pt}
        \centering
        \includegraphics[width=\linewidth]{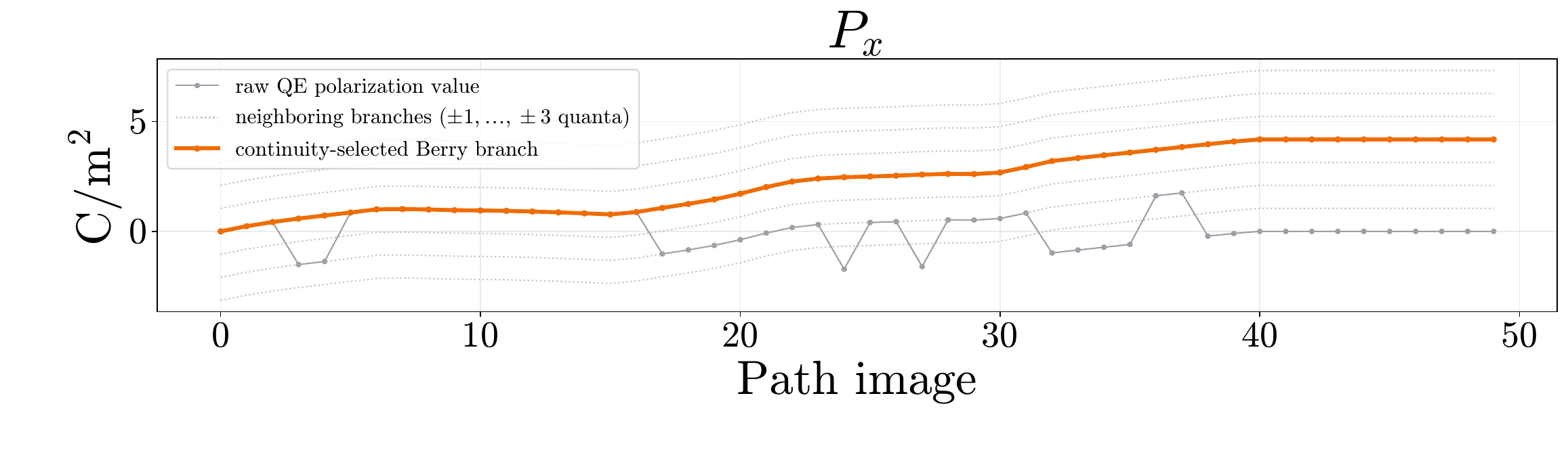}
    \end{minipage}
    \par\smallskip

    \begin{minipage}[t]{0.04\linewidth}
        \vspace{0pt}
        \textbf{c)}
    \end{minipage}%
    \begin{minipage}[t]{0.94\linewidth}
        \vspace{0pt}
        \centering
        \includegraphics[width=\linewidth]{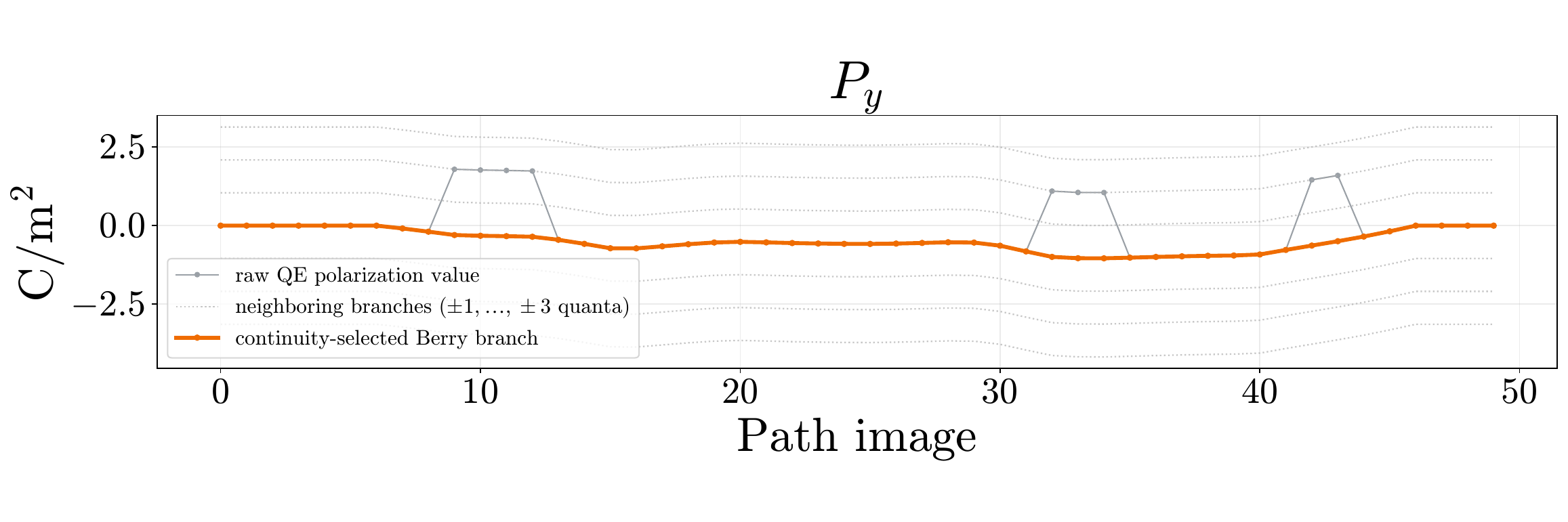}
    \end{minipage}
    \par\smallskip

    \begin{minipage}[t]{0.04\linewidth}
        \vspace{0pt}
        \textbf{d)}
    \end{minipage}%
    \begin{minipage}[t]{0.94\linewidth}
        \vspace{0pt}
        \centering
        \includegraphics[width=\linewidth]{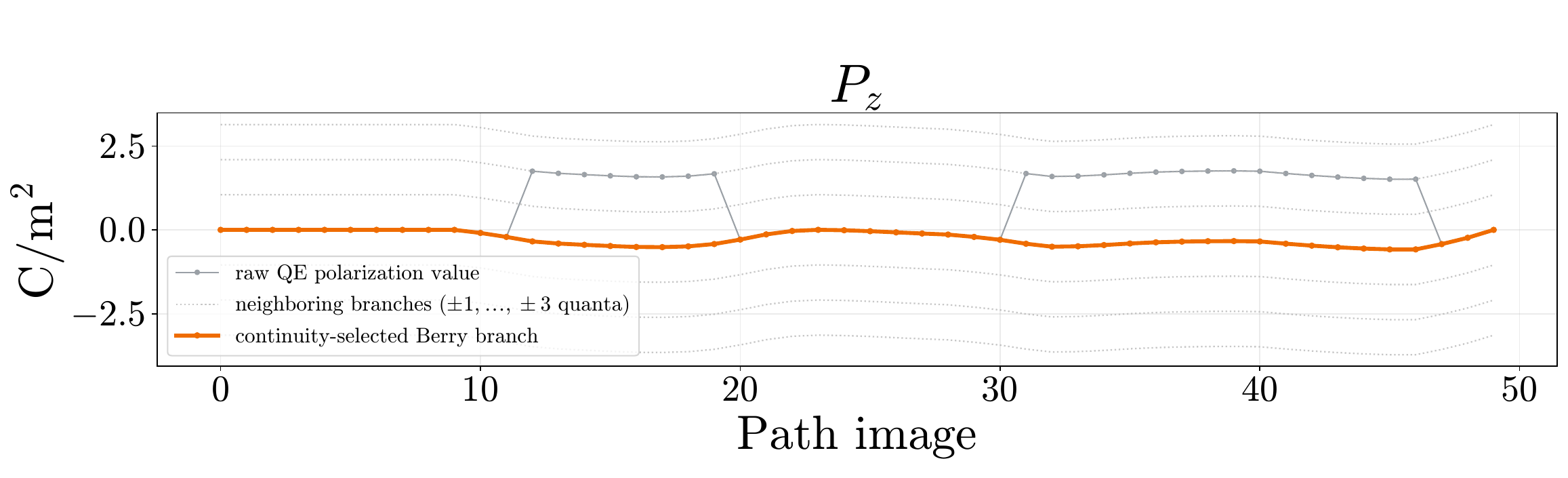}
    \end{minipage}
    \par\smallskip

    \caption{Berry-phase polarization along the iteration~5
    Ti transport path in primitive SrTiO$_3$. Panels (a)--(c)
    show the polarization components $P_x$, $P_y$, and $P_z$,
    respectively. Gray curves show the branch reported by
    Quantum ESPRESSO, dotted curves show neighboring branches
    up to three polarization quanta on either side, and orange
    curves show the branch selected by continuity between
    successive images. (d) The transported charge, expressed
    in units of the elementary charge, reaches $+4$ at the
    endpoint.}
    \label{fig:sto_polarization}
\end{figure}

Along the accepted iteration~5 path, the transverse polarization
components return to their initial values, while the component
along the Ti translation changes by four polarization quanta
(Fig.~\ref{fig:sto_polarization}). The resulting
transported-charge number is
\begin{equation}
    N =
    \frac{\Omega\,\Delta\mathbf{P}\cdot\mathbf{R}}
         {e\,|\mathbf{R}|^2}
    = +4,
\end{equation}
The temporary oxygen displacements
thus allow the sampled trajectory to meet the gap criterion
while recovering the expected Ti OS of $+4$.

\subsection{Ti displacement with Supercell Dilution}

Supercell dilution provides another route to constructing insulating
transport paths. Jiang et al. discuss the dilute limit,
in which a sufficiently large cell reduces interactions between
periodic copies of the displaced atomic sublattice \cite{Jiang2012}.
In a primitive-cell calculation, moving one Ti atom necessarily
displaces its equivalent in every primitive cell. Enlarging the cell
and moving only one of its Ti atoms instead reduces the spatial
density of the displaced sublattice, while allowing the remaining
Ti atoms to retain their equilibrium positions. This changes the
electronic configurations encountered during transport and may
permit an insulating target-only path that is unavailable in the
primitive-cell representation.

\begin{figure}[h!]
    \centering
    \begingroup
    \setlength{\unitlength}{0.001\linewidth}
    \begin{picture}(1000,570)
        \put(35,282){%
            \includegraphics[width=0.50\linewidth]
                {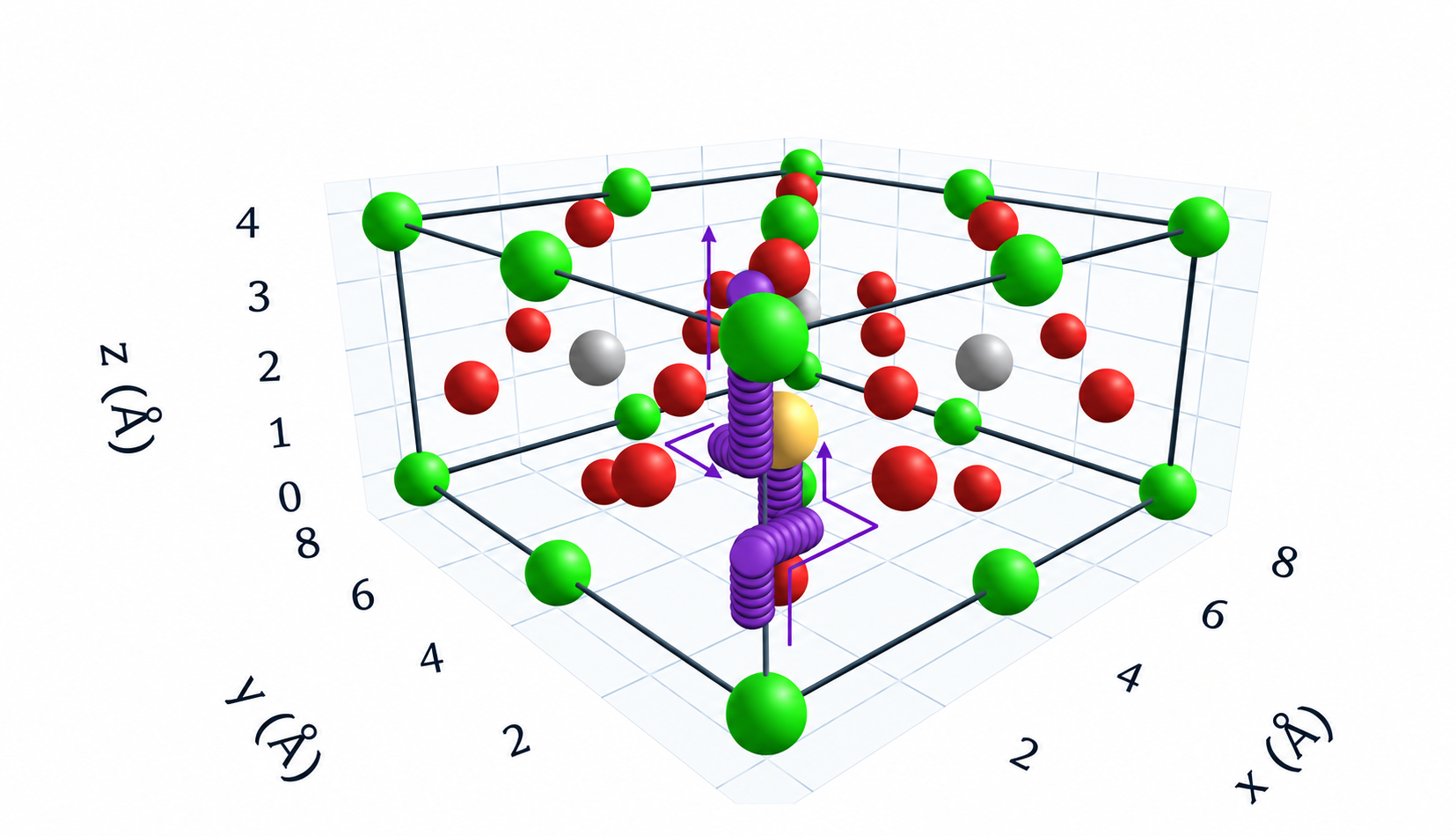}}
    
        \put(0,0){%
            \includegraphics[width=0.51\linewidth]
                {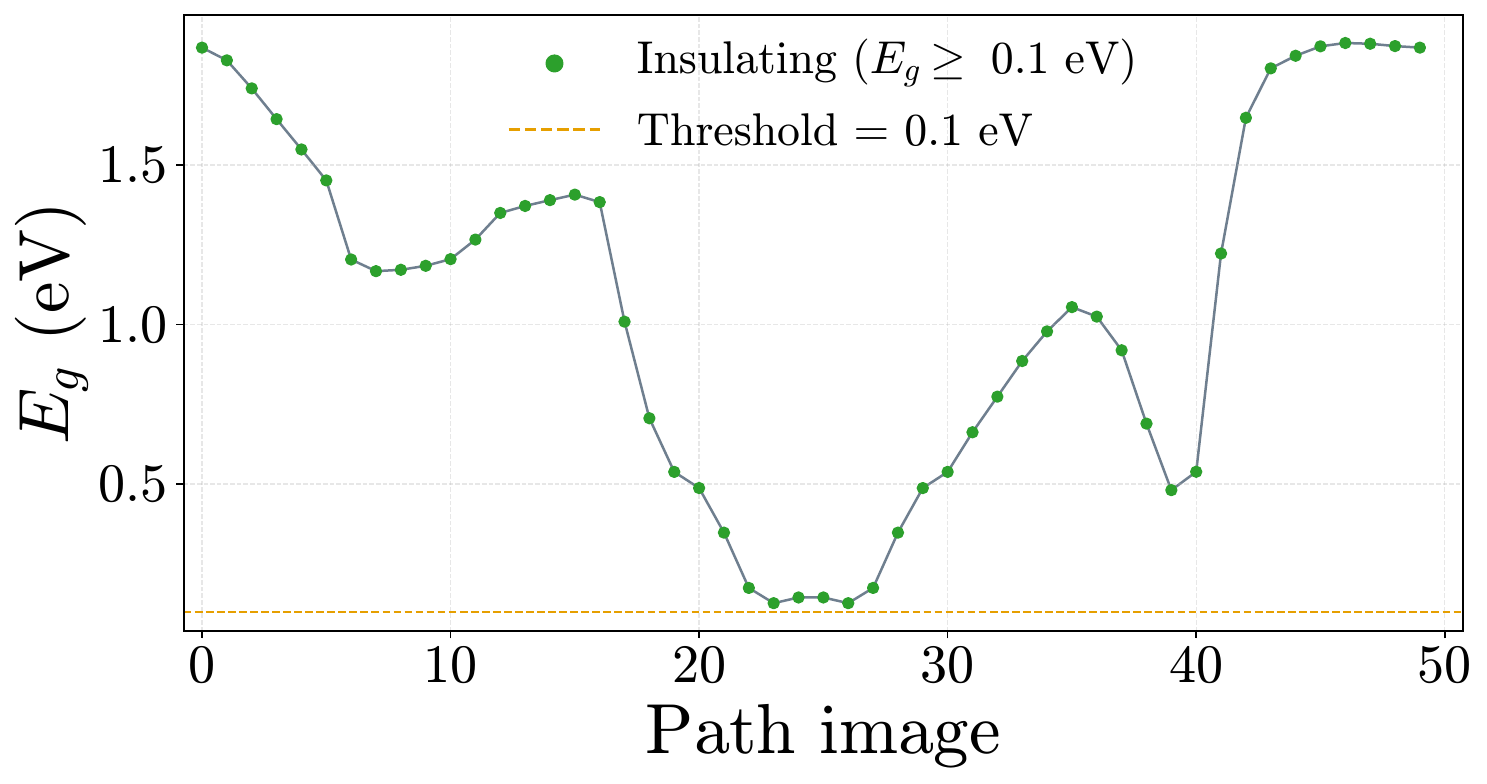}}
    
        \put(550,0){%
            \includegraphics[width=0.45\linewidth]
                {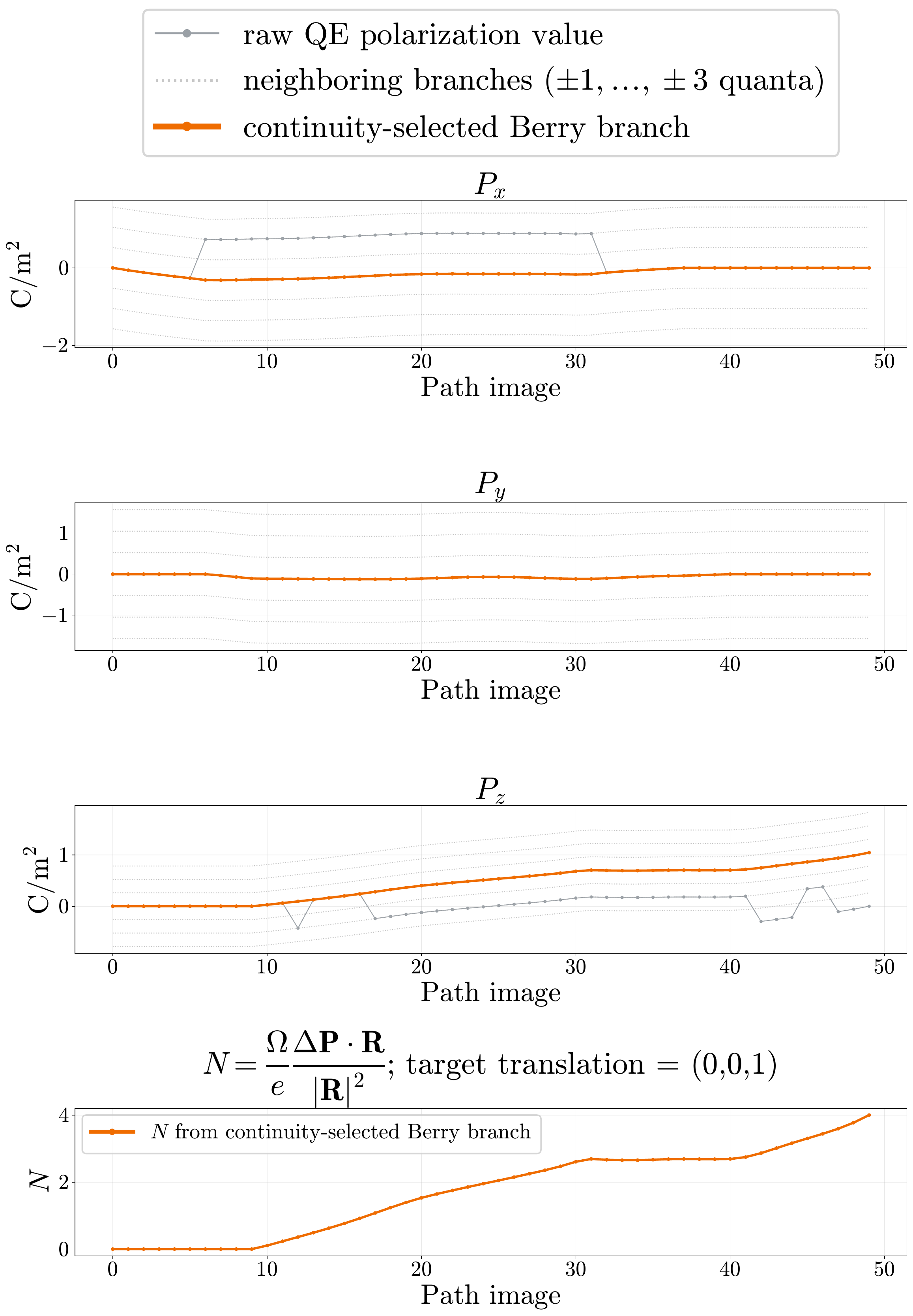}}
    
        \put(12,545){\makebox(0,0)[tl]{\textbf{a)}}}
        \put(12,300){\makebox(0,0)[tl]{\textbf{b)}}}
        \put(525,545){\makebox(0,0)[tl]{\textbf{c)}}}
    \end{picture}
    \endgroup
    \caption{
    Ti displacement path in a
    $2\times2\times1$ SrTiO$_3$ supercell. (a) 1 Ti (yellow) in a $2\times2\times1$ supercell is displaced by the lattice vector (0,0,1). (b) $E_{\mathrm{g, min}}=0.1264~\mathrm{eV}>0.10~\mathrm{eV}$ qualifies the path as insulating. (c) $\Delta\mathbf{P}$ has only non-zero contributions along $(0,0,1)$ and yields the expected value $N=+4$.  
    }
    \label{fig:sto_supercell_transport}
\end{figure}

We examine this approach using a $2\times2\times1$ SrTiO$_3$
supercell containing 20 atoms. Only the selected Ti atom moves;
all other atoms remain fixed throughout the trajectory.
The graph search selects a path with net translation $(0,0,1)$
in supercell fractional coordinates
(Fig.~\ref{fig:sto_supercell_transport}). 
The supercell therefore increases the separation between displaced
periodic copies in the two transverse directions, while retaining
the primitive-cell periodicity along the transport direction.

The interpolated path remains above the $0.10~\mathrm{eV}$
acceptance threshold used for this calculation without any helper
updates. Its minimum sampled gap is $0.1264~\mathrm{eV}$.
Thus, transverse dilution permits a target-only insulating path
under this criterion, whereas the primitive-cell example required
collective oxygen motion to meet its chosen threshold.
The two examples use different acceptance thresholds: the supercell
path would still require further modification to satisfy the
$0.30~\mathrm{eV}$ criterion adopted in the preceding subsection.

Dilution introduces a computational tradeoff. At comparable
real-space sampling resolution, the enlarged displacement domain
generally requires more grid points, and each electronic-structure
calculation involves a larger system. These costs may be offset
by avoiding repeated helper scans and path recalculations.
Supercell enlargement and adaptive helper motion therefore offer
complementary ways to seek insulating trajectories; either could be the less expensive approach for any particular material.

Despite the different trajectory and moving-sublattice density,
the continuously followed Berry-phase polarization yields the
same endpoint transported-charge number, $N=+4$
(Fig.~\ref{fig:sto_supercell_transport}). The polarization response
is converted to polarization quanta using the supercell volume and its target translation
vector. The agreement with the primitive-cell result demonstrates
that, for these two constructed paths, the additional helper
motion changes the route used to preserve the gap while retaining
the recovered Ti OS.

\subsection{H, O displacement in a Molecular H$_2$O Crystal}

The H$_2$O case was presented to demonstrate OS retrieval for a molecular crystal with intramolecular covalent bonds, but it also provides a qualitative comparison to manually constructed paths previously based on chemical intuition by Jiang et al.~\cite{Jiang2012}. We use the same simplified periodic
H$_2$O structure: Each tetragonal unit cell contains one water molecule and has lattice lengths \(a=b=4\) Å and \(c=3\) Å. All cell angles are \(90^\circ\).

The O atom is placed at the origin, with the two H atoms at
$(0,1,0)$ and $(0,0,1)~\text{\AA}$ in Cartesian coordinates.
Both O--H distances are therefore $1~\text{\AA}$, and the
H--O--H angle is $90^\circ$. This deliberately simplified
arrangement provides a direct structural comparison with the
earlier prescribed-path example, rather than representing a
relaxed ice structure.

\begin{figure}[h!]
    \centering
    \begingroup
\setlength{\unitlength}{0.001\linewidth}
\begin{picture}(1000,600)
    \put(12,545){\makebox(0,0)[tl]{\textbf{a)}}}
    \put(105,282){%
        \includegraphics[width=0.4\linewidth,
                             height=0.30\linewidth,
                             keepaspectratio]
            {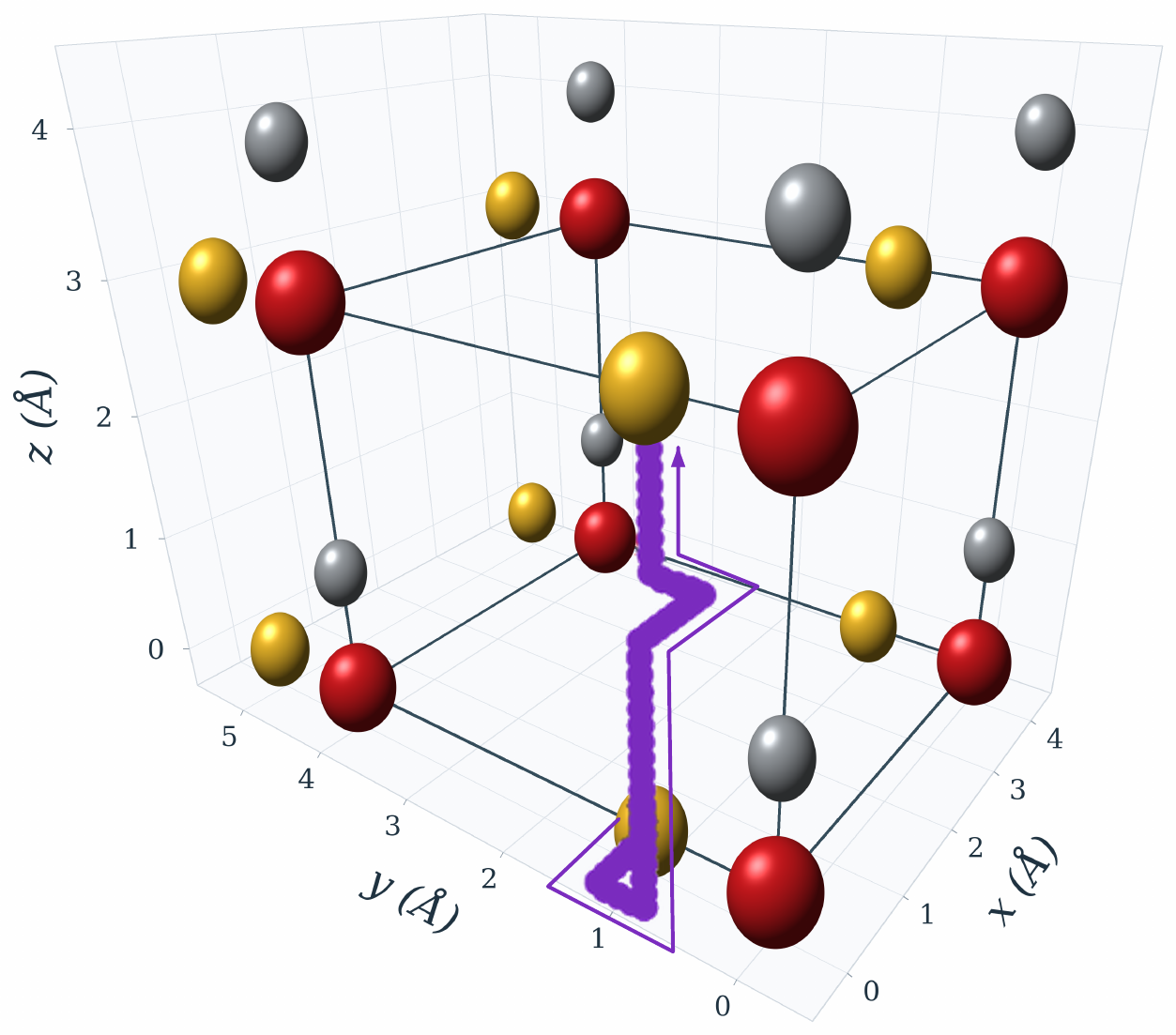}}

    \put(0,0){%
        \includegraphics[width=0.51\linewidth]
            {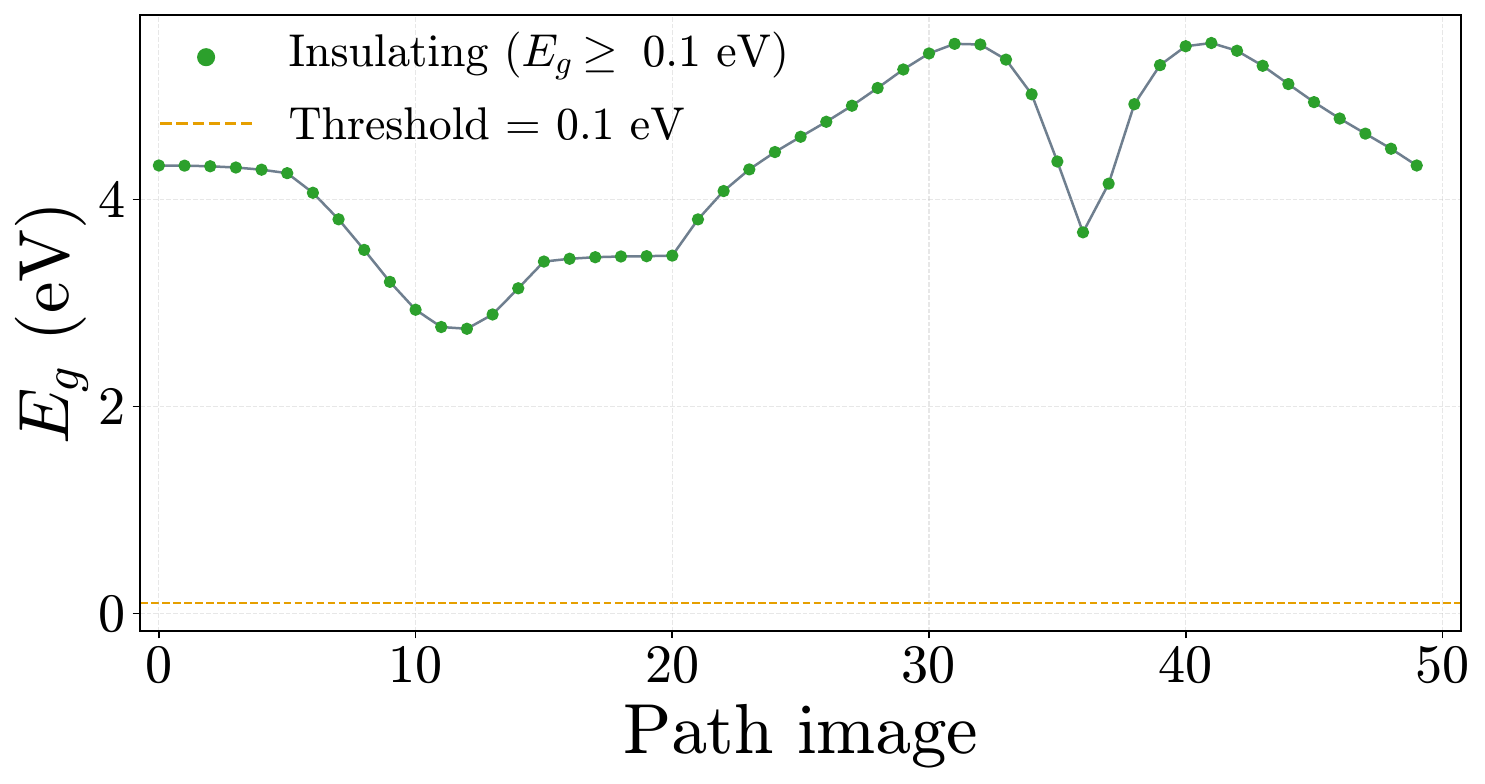}}
    \put(12,300){\makebox(0,0)[tl]{\textbf{b)}}}

    \put(525,545){\makebox(0,0)[tl]{\textbf{c)}}}
    \put(550,0){%
    \includegraphics[width=0.45\linewidth]
        {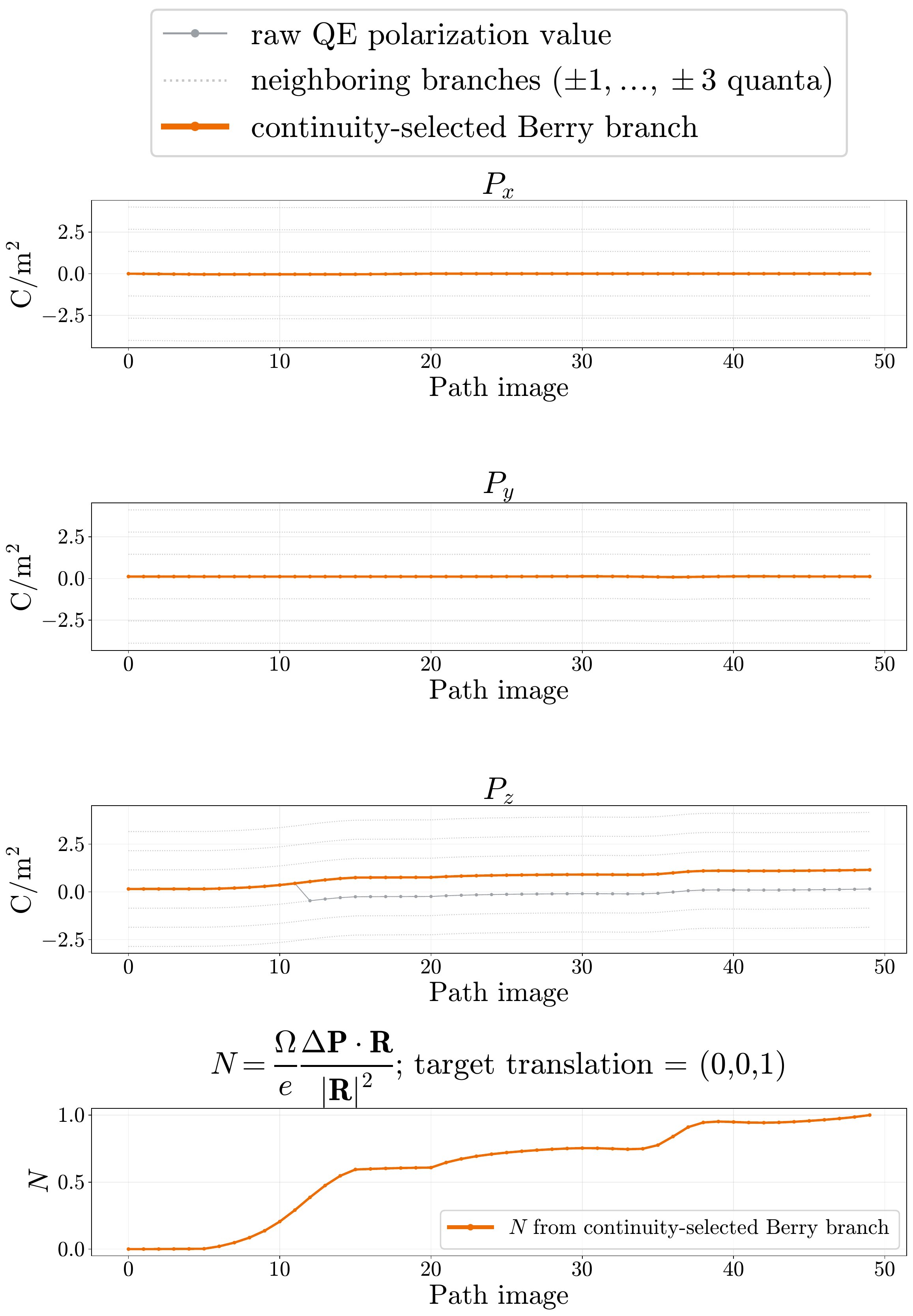}}
\end{picture}

\endgroup
    \caption{
    H displacement path in molecular H$_2$O. (a) H atom (yellow) is displaced by the lattice vector $(0,0,1)$. (b) The minimum gap of $E_{\mathrm{g}, \mathrm{min}}=2.7517 ~\mathrm{eV}$ exceeds the $0.10 ~\mathrm{eV}$ acceptance threshold. (c) The non-zero $\Delta P_z$ contribution yields $N=+1$.
    }
    \label{fig:h2o_h_transport}
\end{figure}

\begin{figure}[H]
    \centering
    \begingroup
    \setlength{\unitlength}{0.001\linewidth}
    \begin{picture}(1000,600)
        \put(255,282){\makebox(0,0)[b]{%
            \includegraphics[width=0.4\linewidth,
                             height=0.30\linewidth,
                             keepaspectratio]
                {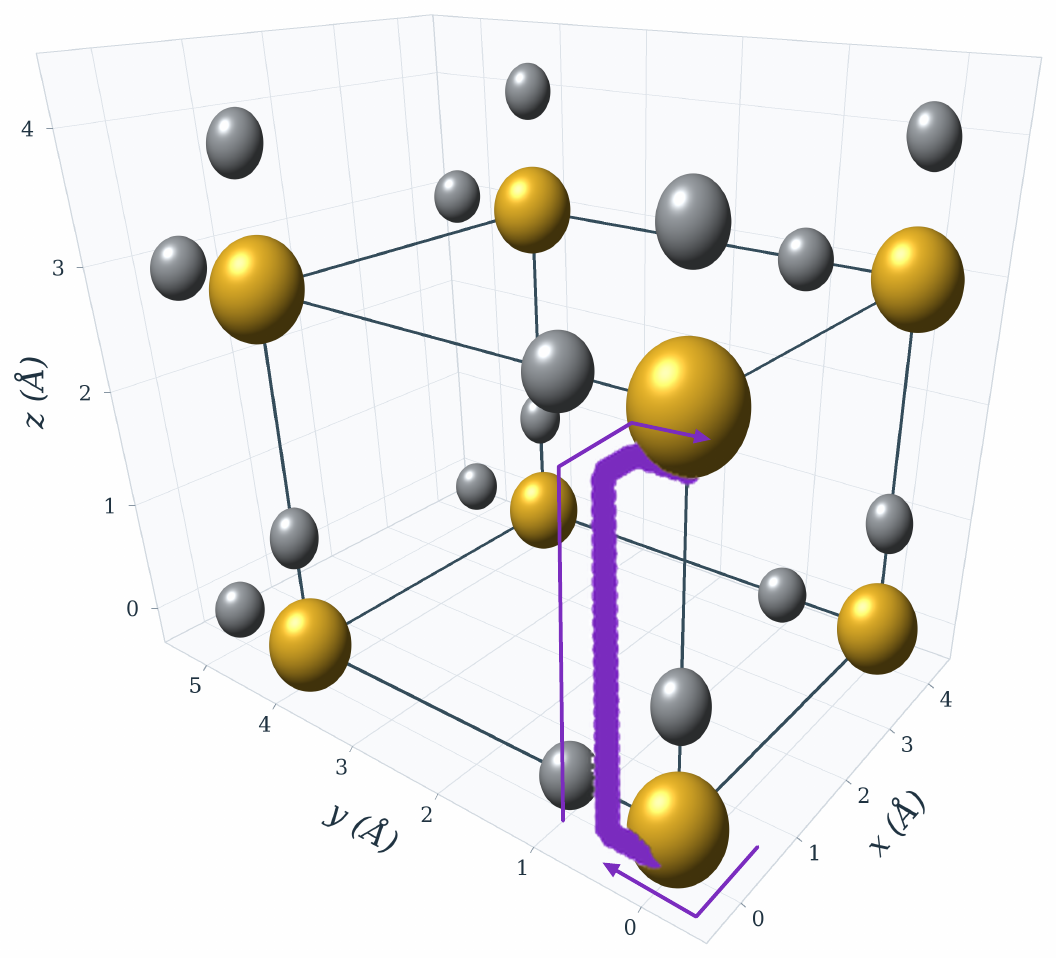}}}
    
        \put(0,0){%
            \includegraphics[width=0.51\linewidth]
                {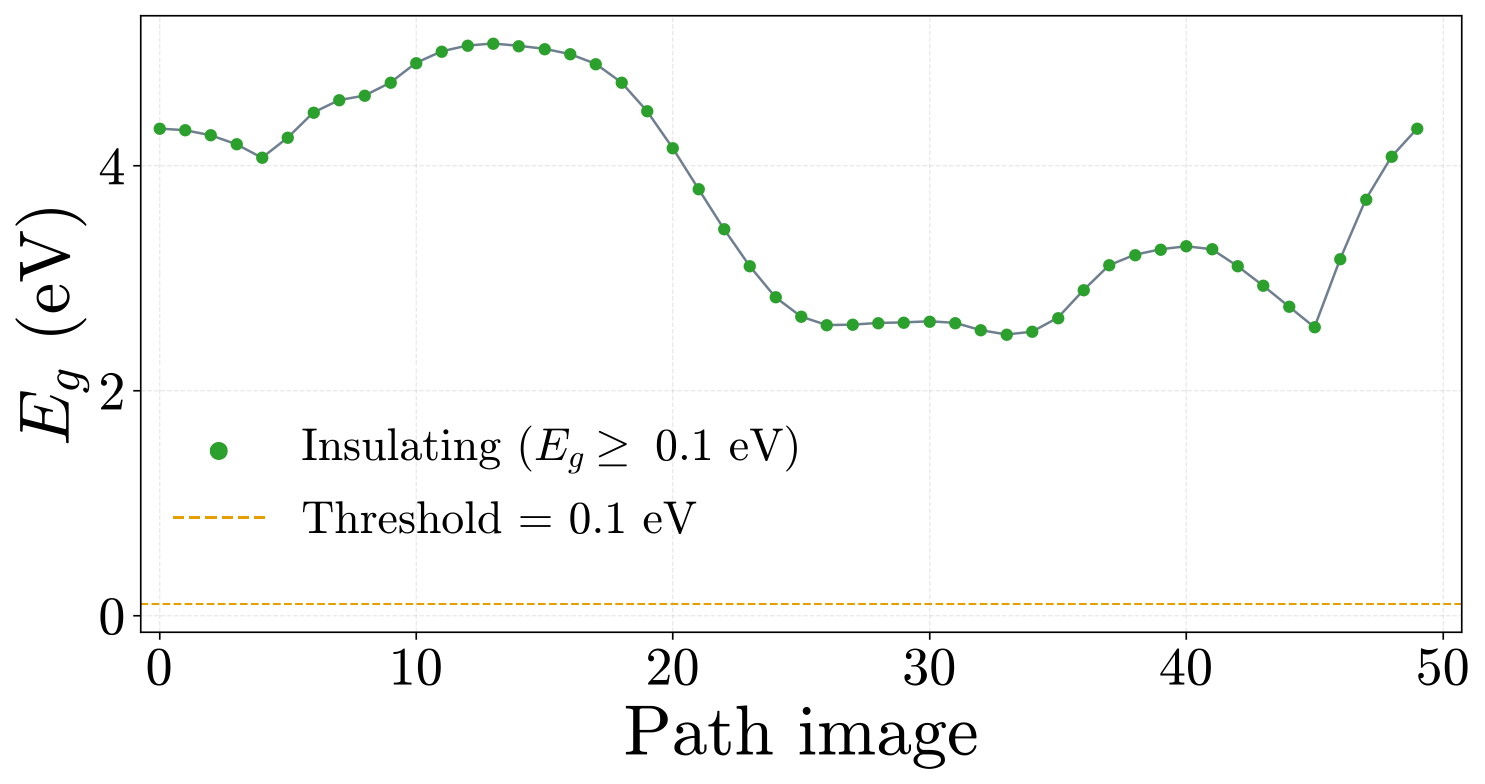}}
    
        \put(550,0){%
            \includegraphics[width=0.45\linewidth]
                {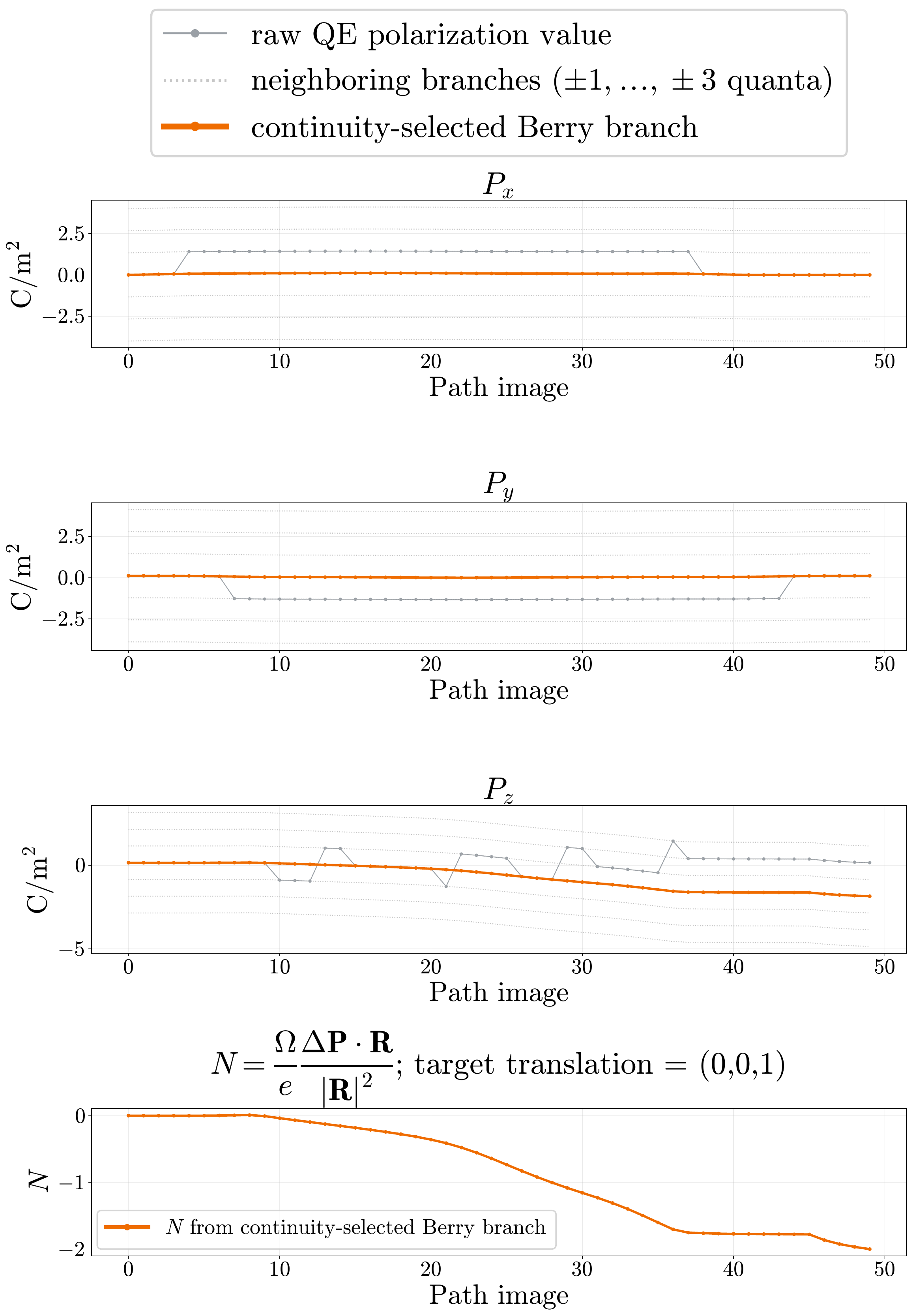}}
    
        \put(12,545){\makebox(0,0)[tl]{\textbf{a)}}}
        \put(12,300){\makebox(0,0)[tl]{\textbf{b)}}}
        \put(525,545){\makebox(0,0)[tl]{\textbf{c)}}}
    \end{picture}
    \endgroup    
    \caption{
    O displacement path in H$_2$O crystal. (a) O atom (yellow) is displaced by the lattice vector $(0,0,1)$. (b) The minimum gap of $E_{\mathrm{min}}=2.4966 ~\mathrm{eV}$ exceeds the $0.10 ~\mathrm{eV}$ insulating threshold. (c) The non-zero $\Delta P_z$ contribution yields $N=-2$ as expected.
    }
    \label{fig:h2o_o_transport}
\end{figure}

Figures~\ref{fig:h2o_h_transport} and
\ref{fig:h2o_o_transport} show the graph-selected trajectories
for H and O transport, respectively. Both paths translate the
target by the lattice vector $(0,0,1)$. Their minimum
recalculated gaps over the 50 path images are
$2.7517~\mathrm{eV}$ for H and $2.4966~\mathrm{eV}$ for O,
well above the $0.10~\mathrm{eV}$ acceptance threshold.
Following continuous Berry-phase polarization branches yields
endpoint transported-charge numbers of $N=+1$ for H and
$N=-2$ for O, with vanishing net transverse polarization
changes. The other H site also yields $N=+1$; its result is
omitted from the figures to avoid repeating the same
OS assignment.

The H trajectory provides a qualitative comparison with the
manual construction of Jiang et al., who combined a straight
segment with a semicircle of radius $1~\text{\AA}$ in the
molecular plane~\cite{Jiang2012}. The graph-selected path
likewise takes a detour through the surrounding atomic
environment, although its piecewise geometry differs from
the prescribed semicircle. Here, the route is selected from
the sampled band-gap field without specifying a circular
shape or imposing an O--H bond-length constraint. The
geometric resemblance suggests that gap-based selection
can recover a related strategy for navigating the atomic
environment, while the agreement in $N$ establishes the
same endpoint charge-transport assignment.

For O transport in molecular H$_2$O, Jiang \textit{et al.}
constructed the first segment of the path by moving the H atoms
as O advanced along the H--O--H bisector, preserving both
O--H distances at their initial value of $1~\text{\AA}$.
The H atoms subsequently returned to their original
positions~\cite{Jiang2012}. Our search imposed no O--H
bond-length constraint. Along the selected path, the nearest
periodic O--H distances ranged from $0.566$ to
$1.622~\text{\AA}$, and at 16 of the 50 images one H lay
outside a $1.40~\text{\AA}$ neighbor cutoff. Despite these
distortions, the minimum calculated gap across the 50 images
was $2.4966~\mathrm{eV}$, and the net polarization change
yielded the same oxygen OS, $N=-2$
(Fig.~\ref{fig:h2o_o_transport}).

Preserving the initial O--H distances was therefore not necessary
for recovering the oxygen OS in this crystal.
Note that it is possible a path that preserves the bond distances could have a larger
minimum gap. However, the practical advantage of the graph search is
that it found a path meeting the gap criterion without requiring
us to specify in advance which distances to maintain.

\begin{figure}[!ht]
    \centering

    \begin{minipage}[t]{0.49\linewidth}
        \vspace{0pt}
        \textbf{a)}\par\smallskip
        \includegraphics[width=\linewidth]
            {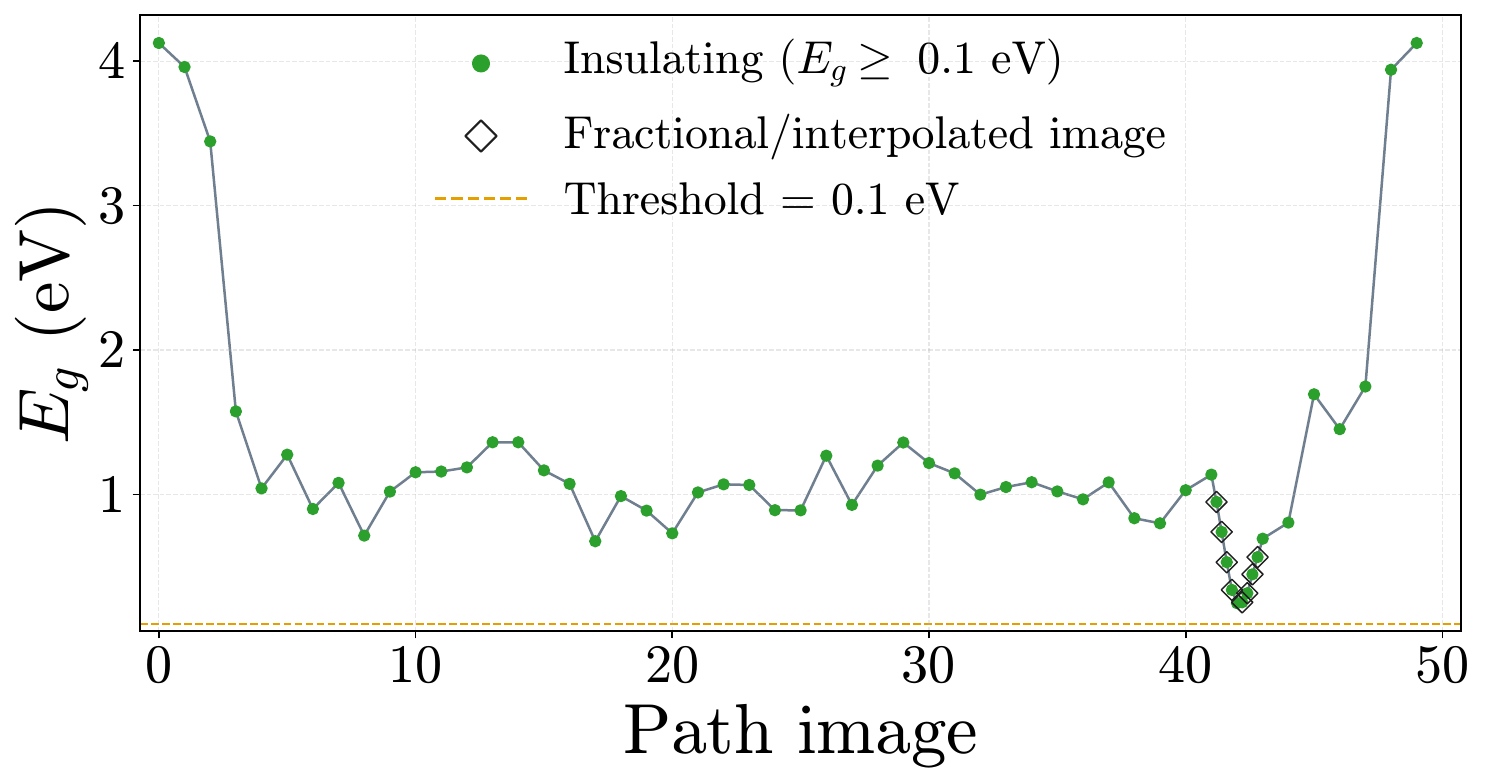}
    \end{minipage}\hfill%
    \begin{minipage}[t]{0.49\linewidth}
        \vspace{0pt}
        \textbf{b)}\par\smallskip
        \includegraphics[width=\linewidth]
            {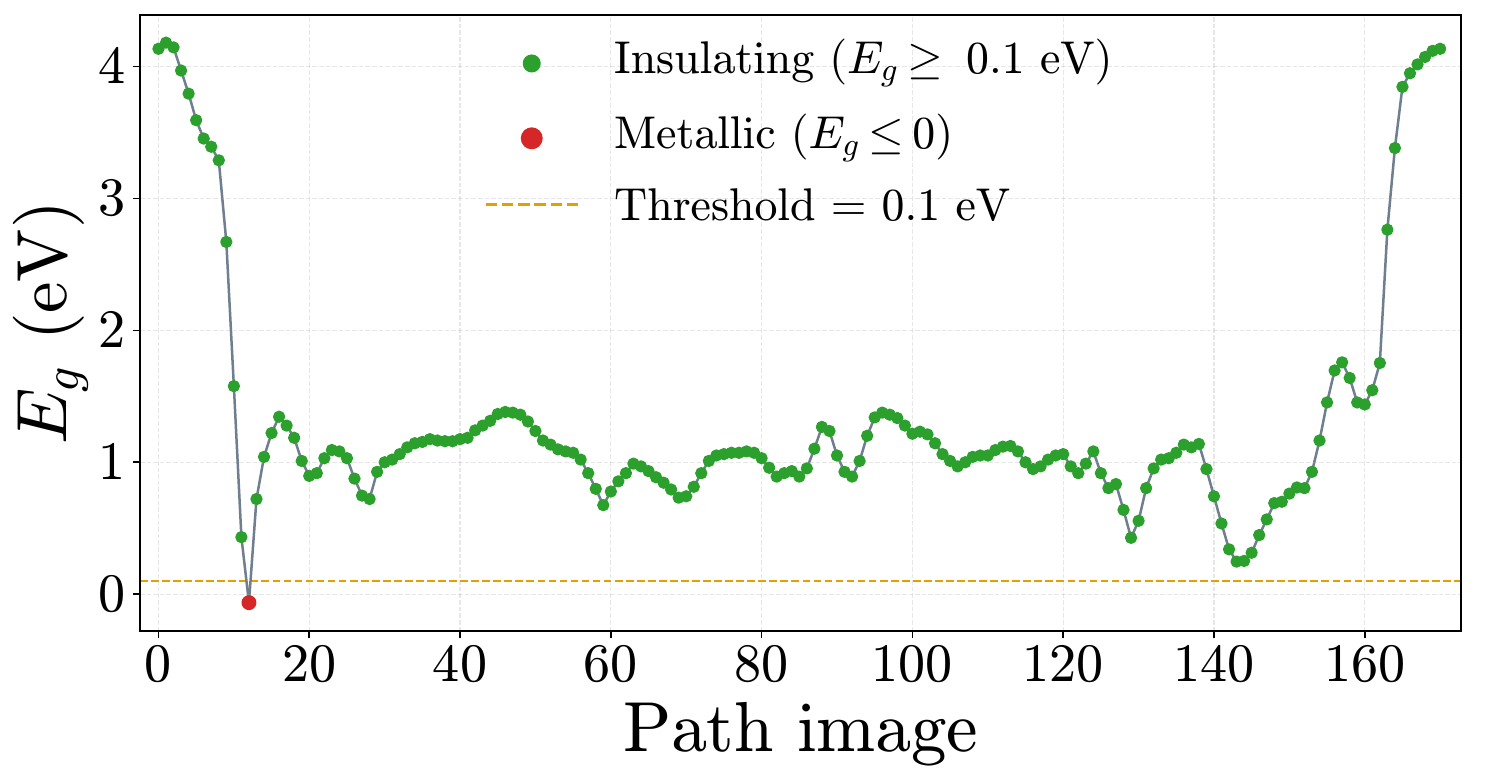}
    \end{minipage}

    \caption{Sensitivity of the calculated band gap to
    image resolution along an O transport path in HfO$_2$.
    (a) Sampling with 58 images: the original 50 images
    supplemented by 8 interpolated images near the minimum.
    (b) Refinement of the same path with 170 images reveals
    a gap closure missed by the 58-image evaluation.}
    \label{fig:hfo2_path_refinement}
\end{figure}

Together, these examples demonstrate the feasibility of a systematic,
reproducible workflow for constructing candidate insulating transport
paths across different bonding environments. Its success nevertheless
depends on both the electronic-structure description and the search
parameters. DFT band gaps depend on the
exchange--correlation functional, pseudopotentials, and numerical
convergence settings, while the accessible trajectories depend on
the target-grid spacing, helper-candidate radius, helper-grid
resolution, and allowed displacement range. Failure to find an
acceptable path therefore does not establish that an insulating path
does not exist. Conversely, positive gaps at discrete graph vertices
or path images do not establish that the intervening configurations
remain insulating: finer interpolation and explicit recalculation
may reveal previously unresolved gap closures. Path acceptance must
therefore be assessed together with convergence of the electronic
sampling, image spacing, and polarization branch selection.
The resulting trajectories serve to evaluate adiabatic charge
transport; they are not necessarily energetically favorable
migration mechanisms. Finer interpolation and explicit recalculation may reveal
previously unresolved gap closures, as illustrated by O transport
in HfO$_2$ in Fig.~\ref{fig:hfo2_path_refinement}. 

\section{Conclusion}

A polarization-based OS calculation requires the crystal
to remain insulating throughout the displacement of an atom by a
lattice vector. A positive band gap at every sampled image does not
by itself establish this condition. For O transport in HfO$_2$,
refining the same trajectory from 58 to 170 images revealed a gap
closure that the coarser sampling had missed. Path acceptance must
therefore be checked with respect to image spacing and
electronic-structure convergence, and the polarization must be
followed along a continuous branch. Conversely, failure to find a
path on a finite displacement grid does not rule out an insulating
route outside the sampled configurations.

The principal computational cost is evaluating the band gap across
the target-displacement grid and at candidate helper positions.
Adaptive sampling near gap minima could reduce this cost. The
sampled configurations could also be used to train models for
band-gap prediction~\cite{Chen2019MEGNet,Chen2021MultiFidelity},
although their accuracy for strongly distorted structures would
need to be tested against explicit calculations, particularly near
gap closures. Broader benchmarks are needed to quantify how the
cost and success rate depend on the grid spacing and the range of
allowed helper motion. Furthermore, the present tests were restricted to
nonmagnetic materials. Extending the symmetry reduction to
magnetically ordered crystals would require identifying the
operations that preserve the magnetic
configuration~\cite{Shinohara2023}.

In cubic SrTiO$_3$, two distinct Ti trajectories yielded the same
OS of $+4$. In the primitive cell, searching over one
neighboring atom at a time produced coordinated motion of several
O atoms. Improving the gap at one image could shift the bottleneck
to another, making it necessary to recalculate the full trajectory
after each update. The resulting path exceeded the
$0.30~\mathrm{eV}$ threshold at all sampled images. In the
$2\times2\times1$ supercell, displacing only one of the four Ti
atoms gave a target-only path that met the $0.10~\mathrm{eV}$
threshold used for that calculation. In molecular H$_2$O, the
graph-selected paths recovered $+1$ for H and $-2$ for O, in
agreement with the prescribed paths of Jiang et al.~\cite{Jiang2012}.
The O path met the gap criterion despite substantial changes in
both O--H distances. Thus, recovering the oxygen OS in this crystal did not require specifying in advance which
molecular distances to preserve.

In summary, we developed a first-principles method for constructing
candidate insulating paths for topological OS
calculations. After evaluating the band gap at symmetry-inequivalent target displacements, we use a graph search to select the path with the
largest minimum gap among the allowed routes on the grid. If the
interpolated path falls below the prescribed threshold, local
searches identify displacements of neighboring helper atoms that raise the
gap at the bottleneck. Successive updates can build up collective
motion without enumerating all combinations of atomic displacements.
The calculated band gap thus guides the construction of the
trajectory, and the net change in Berry-phase polarization along
that trajectory gives the OS. The implementation is available at
\url{https://github.com/rappegroup/ORBIT}. This OS calculation tool allows us to construct an insulating path without manual intervention, making the chemical insights of OS more available for future studies. 

\section*{Acknowledgements}
The authors thank Dr. Tan Zhang for the helpful discussions. This project was supported by the Condensed Phase and Interfacial Molecular Science (CPIMS) program, a basic research funding program within the U.S. Department of Energy, under grant number DE-SC0026196. Computational support was provided by the National Energy Research Scientific Computing Center (NERSC), a U.S. Department of Energy, Office
of Science User Facility located at Lawrence Berkeley National Laboratory, operated under
Contract No. DE-AC02-05CH11231.

\pagebreak

\printbibliography

\end{document}